\pdfoutput=1
\documentclass[10pt, a4paper]{article}
\usepackage[T2A]{fontenc}
\usepackage[utf8]{inputenc}
\usepackage[english]{babel}
\usepackage{amssymb,graphicx}
\usepackage{amsmath,amsfonts}
\usepackage{amsthm}
\usepackage{bm}
\usepackage{framed}
\usepackage{fullpage}
\usepackage[makeroom]{cancel}
\usepackage[export]{adjustbox} 
\usepackage{feynmf}
\usepackage{microtype}
\usepackage{hyperref}

 \newcommand{\Tr}{\mathop{\mathrm{Tr}}\nolimits}

 \newcommand{\arctg}{\mathop{\mathrm{arctg}}\nolimits}
 \newcommand{\tg}{\mathop{\mathrm{tg}}\nolimits}

 \newcommand{\hdeg}{\mathop{\mathrm{hdeg}}\nolimits}
 \newcommand{\vdeg}{\mathop{\mathrm{vdeg}}\nolimits}

 \newtheorem{thm}{Theorem}[section]
 
 \newtheorem{cor}[thm]{Corollary}
 \newtheorem{prop}[thm]{Proposition}
 \newtheorem{dfn}[thm]{Definition}
 \newtheorem{conj}[thm]{Conjecture}

 \theoremstyle{remark}
 
 \newtheorem{rmk}[thm]{Remark}

\title{\textbf{Wall-crossing in $\mathcal{N}=2$ gauge theories\\
    and coproducts on shifted loop quantum group}}
\author{Yegor Zenkevich\thanks{yegor.zenkevich@gmail.com}\\
  \small \textit{School of Mathematics, University of Edinburgh,
    UK}\footnote{On leave from ITMP MSU.}}  \date{}
\begin{document}
\maketitle
\vspace{-40ex}
\noindent
\textit{To T.} 
\vspace{34ex}

\begin{abstract}
  We describe a family of coproducts on shifted loop quantum group
  $U_{\bm{v}}^b(L\mathfrak{sl}_2)$ which includes coproducts of both
  Drinfeld and Drinfeld-Jimbo type. The coproducts are naturally
  parametrised by a moduli space partitioned into chambers by
  codimension one walls associated to Drinfeld twist transformations.

  This structure gives a universal in $N_c$ and $N_f$ description of
  wall-crossing in $4d$ $\mathcal{N}=2$ $SU(N_c)$ gauge theories with
  $N_f \leq 2N_c$ fundamental hypermultiplets at weak coupling. We
  also prove the trace formula for Schur indices of these theories.
\end{abstract}


\section{Introduction}
\label{sec:introduction}
Quantum algebras arise in many branches of mathematical physics. They
underlie exact solutions in quantum integrable lattice
models~\cite{Baxter}, describe monodromies of conformal blocks in
two-dimensional conformal field theories~\cite{Kohno, Drinfeld} and
appear naturally in four-dimensional Chern-Simons
theories~\cite{Costello}.

The example that we are going to consider here is the class of loop
algebras of four-dimensional $\mathcal{N}=2$ supersymmetric gauge
theories. Let us put a gauge theory on $\mathbb{C}_q \times \mathbb{R}
\times S^1$ where the index $q$ indicates equivariant action on
$\mathbb{C}$ when going around the circle $S^1$. The theory supports
Wilson-'t Hooft loop operators wrapping $S^1$ which we place at the
origin of $\mathbb{C}_q$ and at arbitrary points in $\mathbb{R}$ which
we understand as ``time'' coordinate (although we still consider the
background to be Euclidean). For loop operators preserving enough
supersymmetry the expectation value of the product of operators does
not depend on the distance between them, only on their
ordering. However, the dependence on the ordering is nontrivial, i.e.
the algebra of loop operators is non-commutative and
$\mathcal{O}_1(t_1) \mathcal{O}_2(t_2) \neq \mathcal{O}_2(t_1)
\mathcal{O}_1(t_2) $ for general loop operators $\mathcal{O}_{1,2}$
placed at points $t_{1,2} \in \mathbb{R}$. This non-commutative
algebra is known as the quantum $K$-theoretic Coulomb branch algebra
of the gauge theory~\cite{BFN}.

The class of quiver gauge theories consists of theories with gauge
group a product of $U(N_i)$'s living at the nodes of a quiver $Q$
coupled to hypermultiplets in bifundamental representations
corresponding to arrows of $Q$ and hypermultiplets in fundamental
representations corresponding to frozen nodes of $Q$.  $K$-theoretic
Coulomb branch algebras $\mathcal{A}_q$ of such theories can be
described as the images of shifted loop quantum group of type $Q$
taken in a special representation called GKLO type
representation~\cite{GKLO}.

Shifted loop quantum groups are generalizations of quantum affine
algebras in which some of the modes of the generating currents are
allowed to vanish. In this paper we will focus on $Q$ being a single
node (possibly with a number of frozen nodes connected to it), so that
the relevant quantum algebra is shifted loop quantum group
$U_{\bm{v}}^b(L \mathfrak{sl}_2)$, where $\bm{v}^2=q$.  We introduce
this algebra in sec.~\ref{sec:shifted-loop-quantum}. The value of the
shift $b = N_f - 2N_c$ is determined by the rank of the gauge group
$U(N_c)$ and the number $N_f$ of fundamental
hypermultiplets. Physically $b$ is the coefficient in front of the
beta-function which determines the scaling of the coupling constant of
the theory at high energies. $b<0$ corresponds to asymptotically free
theories, $b=0$ to asymptotically superconformal theories and $b>0$
leads to theories which suffer from the Landau pole problem in the
UV. In this paper we will only consider theories that behave well at
high energies, hence $N_f - 2N_c \leq 0$.

It can be shown that GKLO type representations which describe the loop
operator algebra of our gauge theories can be viewed as tensor
products of two types of elementary representations which we present
in sec.~\ref{sec:repr-shift-quant}: vector representations
$\mathcal{V}$ with shift $-2$ and positive prefundamental
representations $L^{+}(m)$ with shift $+1$. The GKLO representation
corresponding to a $U(N_c)$ theory with $N_f$ fundamental
hypermultiplets is $\mathcal{V}^{\otimes N_c} \otimes
\bigotimes_{i=1}^{N_f} L^{+}(m_i)$, where $m_i$ are (exponentiated)
masses of the hypermultiplets. The shift is additive under tensor
products of representations, so the total shift in this representation
is $N_f - 2N_c$ as it should be. The reason for such simple
decomposition of the representation is the existence of coproduct maps
on $U_{\bm{v}}^b(L \mathfrak{sl}_2)$~\cite{FKPRW,FT1}, which allows
one to take tensor products of elementary representations.

It turns out that there are in fact many different coproducts maps on
$U_{\bm{v}}^b(L \mathfrak{sl}_2)$. Two of them were known~\cite{FT1},
and in sec.~\ref{sec:coproducts} we introduce a whole family of them
parametrised by a moduli space $\overline{\mathcal{M}}$. Similar
construction for unshifted algebras was recently proposed
in~\cite{Negut}. Which coproduct to use when taking the tensor product
of vector and prefundamental representations to build the GKLO
representation?

In fact, different coproducts give different descriptions of the same
algebra. The key insight of~\cite{Z25} is that the moduli space
$\overline{\mathcal{M}}$ of coproducts also parametrises the phase of
loop operators. As shown in~\cite{GMN} this phase specifies which
subalgebra of the supersymmetry algebra the loop operator
preserves. According to~\cite{GMN} walls in $\overline{\mathcal{M}}$
corresponding to phases of the central charges of the stable BPS
states in the gauge theory. Algebraically, these walls correspond to
natural transformations of the coproduct by Drinfeld twists. To each
wall, therefore, one can associate a ``wall Drinfeld
twist''. Evaluating this twist in $\mathcal{V}^{\otimes N_c} \otimes
\bigotimes_{i=1}^{N_f} L^{+}(m_i)$ one gets the quantum dilogarithm
factors corresponding to the stable BPS particles with the phase of
the central charge lying on the wall. Following through all the walls
allows one to determine the complete spectrum of stable BPS particles
of the theory at a given point in the vacuum moduli space. The product
of Drinfeld twists corresponding to all stable BPS particles is
essentially the $R$-matrix of the shifted loop quantum group. It is
also called the spectrum generator and it remains constant as the
parameters of the theory are varied.

We describe the moduli space $\overline{\mathcal{M}}$, the family of
coproducts, and Drinfeld twists associated to walls in
sec.~\ref{sec:repr-shift-quant}. We also describe the factorisation of
the shifted analogues of the universal $R$-matrices, similar to that
of Khoroshkin and Tolstoy~\cite{KT}. In
sec.~\ref{sec:wall-cross-mathc} using our description of coproducts,
Drinfeld twists and $R$-matrices we analyze the spectrum of BPS
particles in the weak coupling chambers of the vacuum moduli space of
some $\mathcal{N}=2$ gauge theories.  In
sec.~\ref{sec:schur-index-from} we prove the
relation~\cite{Cordova:2015nma} between the Schur index counting
protected local operators in gauge theory and the trace of the double
of the spectrum generator.

This paper is the natural generalisation of the work~\cite{Z25} where
four-dimensional $\mathcal{N}=4$ theories were considered and
wall-crossing in them was described by changing the coproduct on the
simplest quantum toroidal algebra
$U_{q,t}(\widehat{\widehat{\mathfrak{gl}}}_1)$. The corresponding
quiver $Q$ consisted of a single node and one loop. The family of
$\mathcal{N}=2$ theories that we consider here corresponds to
eliminating the loop in $Q$, and can be obtained in the limit of $t
\to 0$~\cite{Bourgine}.

The paper consists of two parts:
sec.~\ref{sec:shifted-loop-quantum},~\ref{sec:coproducts},
and~\ref{sec:repr-shift-quant} are more mathematical,
sec.~\ref{sec:wall-cross-mathc},~\ref{sec:schur-index-from} contain
gauge theory results.

\paragraph{Notations.}
\label{sec:notations}
Let $\mathfrak{h} \subset \widehat{\mathfrak{sl}}_2$ be the Cartan
subalgebra of the affine algebra $\widehat{\mathfrak{sl}}_2$. Let
$\mathbf{\Delta} \subset \mathfrak{h}^{*}$ be the root system of type
$A^{(1)}_{1}$, and $\Pi_{+} = \{\alpha_0, \alpha_1\}$ the set of
simple roots. We denote the indecomposable imaginary root by $\delta =
\alpha_0 + \alpha_1$. 
We use $\bm{v}$ for the quantum parameter of the loop
quantum group $U_{\bm{v}}^b(L \mathfrak{sl}_2)$.

\section{Shifted loop quantum group $U_{\bm{v}}^b(L\mathfrak{sl}_2)$}
\label{sec:shifted-loop-quantum}

This section collects the definitions and known results about the
shifted loop quantum group $U_{\bm{v}}^b(L\mathfrak{sl}_2)$.

In sec.~\ref{sec:algebra-autom} we recall the definitions of the
shifted loop quantum group $U_{\bm{v}}^b(L\mathfrak{sl}_2)$, i.e.\
shifted quantum affine algebra
$U_{\bm{v}}^b(\widehat{\mathfrak{sl}}_2)$ with trivial central
charge. In what follows we will use two presentations of the
algebra. The Drinfeld type presentation is written in terms of
generating currents. The shifted algebra
$U_{\bm{v}}^b(L\mathfrak{sl}_2)$ differs from the unshifted one
$U_{\bm{v}}(L\mathfrak{sl}_2)$ by the property that the mode
expansions of its Cartan generating currents $\psi^{\pm}(z)$ start not
from a constant, but from a fixed integer powers $z^{b_{\pm}}$ of the
generating variable $z$. The pair of powers $(b_{+}, b_{-})$ are
called the shift. Although the shifted algebra looks most natural in
the Drinfeld presentation, the other, Levendorski type presentation,
which we also recall below, is sometimes more convenient because it
has only finitely many generators. For completeness we also collect
some natural automorphisms of the algebra
$U_{\bm{v}}^b(L\mathfrak{sl}_2)$ as well as homomorphisms between
algebras with different values of $(b_{+}, b_{-})$. In particular, we
explain that all algebras with the same $b = b_{+}+b_{-}$ are
isomorphic.

In sec.~\ref{sec:two-stand-copr} we pass to the discussion of two
known coproduct homomorphisms taking the shifted algebra
$U_{\bm{v}}^b(L\mathfrak{sl}_2)$ into a tensor product of a pair of
shifted algebras. These are the maps which define the action of the
algebra on tensor products of its representations.  Under coproduct
maps the shift $b$ is additive (it behaves similarly to the central
charge, and in fact can be viewed as such), so for each $b$ there are
potentially many coproduct homomorphisms --- one for each splitting $b
= b_1 + b_2$. By a slight abuse of terminology we will call all of
these maps coproducts. There are two known types of them: the Drinfeld
type topological (i.e.~involving infinite sums of generators)
coproduct which is natural in terms of the Drinfeld currents, and the
Drinfeld-Jimbo type coproduct, which is natural in the Levendorski
presentation.

In the next section (sec.~\ref{sec:coproducts}) we will incoporate
both the Drinfeld and Drinfeld-Jimbo type coproduct into a common
family parametrized by a moduli space.

\subsection{Algebra $U_{\bm{v}}^b(L\mathfrak{sl}_2)$ and its
  automorphisms}
\label{sec:algebra-autom}

\paragraph{Drinfeld presentation.}
\label{sec:drinf-pres}
Following~\cite{FT1} we define the shifted loop quantum group of type
$U_{\bm{v}}^b(L\mathfrak{sl}_2)$ using Drinfeld type presentation.
\begin{dfn}
  \label{sec:drinf-pres-1}
  Let $b^{+}, b^{-} \in \mathbb{Z}$. The $(b^{+}, b^{-})$-shifted loop
  quantum group $U_{\bm{v}}^{(b^{+}, b^{-})} (L\mathfrak{sl}_2)$ is
  generated by $e_n$, $f_n$, with $n \in \mathbb{Z}$, $\psi^{\pm}_{\pm
    r}$ with $r \in \mathbb{Z}_{\geq - b^{\pm}}$ which can be
  collected into the generating currents
  \begin{equation}
    \label{eq:17}
  e(z) = \sum_{n \in
    \mathbb{Z}} e_n z^{-n}, \qquad f(z) = \sum_{n \in \mathbb{Z}} f_n
  z^{-n}, \qquad \psi^{\pm}(z) = \sum_{n = - b^{\pm}}^{\infty}
  \psi^{\pm}_{\pm n} z^{\mp n},  
  \end{equation}
   satisfying the relations
  \begin{align}
    \label{eq:6}
    [\psi^{\epsilon}(z), \psi^{\epsilon'}(w)] &= 0 \qquad \text{for} \quad
    \epsilon, \epsilon' = \pm,\\
    (z- \bm{v}^2 w) e(z) e(w) &= (\bm{v}^2 z - w) e(w) e(z),\label{eq:9}\\
    (\bm{v}^2 z- w) f(z) f(w) &= (z - \bm{v}^2 w) f(w) f(z),\label{eq:10}\\
    (z- \bm{v}^2 w) \psi^{\pm}(z) e(w) &= (\bm{v}^2 z - w) e(w) \psi^{\pm}(z),\label{eq:11}\\
    (\bm{v}^2z-  w) \psi^{\pm}(z) f(w) &= (z - \bm{v}^2 w) f(w) \psi^{\pm}(z),\label{eq:12}\\
    [e(z), f(w)] &= \frac{\delta \left( \frac{z}{w} \right)}{\bm{v}
      -\bm{v}^{-1}} (\psi^{+}(w) - \psi^{-}(w)),\label{eq:13}
  \end{align}
  and $\psi^{\pm}_{\mp b^{\pm}}$ are assumed to be invertible.
\end{dfn}

It is convenient to define $h_n$, $n \in \mathbb{Z} \backslash \{ 0\}$
as follows:
\begin{equation}
  \label{eq:14}
  \psi^{\pm}(z) = \psi^{\pm}_{\mp b^{\pm}}z^{\pm b^{\pm}} \exp \left[ \pm (\bm{v}-
    \bm{v}^{-1})\sum_{n \geq 1} h_{\pm n} z^{\mp n}
  \right].
\end{equation}
Eqs.~\eqref{eq:11},~\eqref{eq:12} and the definition~\eqref{eq:14}
imply the following commutation relations for $\psi^{\pm}_{\mp
  b^{\pm}}$ and $h_n$:
\begin{align}
  \label{eq:8}
  \psi^{\pm}_{\mp b^{\pm}} e_n &= \bm{v}^{\pm 2}  e_n \psi^{\pm}_{\mp b^{\pm}},\\
  \psi^{\pm}_{\mp b^{\pm}} f_n &= \bm{v}^{\mp 2}  f_n \psi^{\pm}_{\mp
    b^{\pm}},\label{eq:24}\\
  [h_n , e_m] &= \frac{\bm{v}^{2n} - \bm{v}^{-2n}}{n(\bm{v} - \bm{v}^{-1})} e_{n+m},\\
  [h_n , f_m] &= -\frac{\bm{v}^{2n} - \bm{v}^{-2n}}{n(\bm{v} - \bm{v}^{-1})} f_{n+m}.
\end{align}

\begin{rmk}
  The algebras $U_{\bm{v}}^{(b^{+}, b^{-})} (L\mathfrak{sl}_2)$ with
  the same $b = b^{+}+ b^{-}$ are isomorphic to each other. Indeed,
  the maps $j_{\pm}:U_{\bm{v}}^{(b^{+}, b^{-})} (L\mathfrak{sl}_2) \to U_{\bm{v}}^{(b^{+}-1,
    b^{-}+1)} (L\mathfrak{sl}_2)$ given by
  \begin{align}
    \label{eq:15}
    j_{+}(e(z)) &= z\, e(z),\\
    j_{+}(f(z)) &= f(z),\\
    j_{+}(\psi^{\pm}(z)) &= z\, \psi^{\pm}(z)
  \end{align}
  and
  \begin{align}
    \label{eq:45}
     j_{-}(e(z)) &= e(z),\\
    j_{-}(f(z)) &= z\, f(z),\\
    j_{-}(\psi^{\pm}(z)) &= z\, \psi^{\pm}(z)
  \end{align}
  are two (commuting) isomorphisms.  We will write $U_{\bm{v}}^b
  (L\mathfrak{sl}_2)$ for $U_{\bm{v}}^{(0,b)} (L\mathfrak{sl}_2)$
  henceforth. We also notice that $U_{\bm{v}}^0 (L\mathfrak{sl}_2) =
  U_{\bm{v}} (L\mathfrak{sl}_2)$ gives the standard unshifted loop
  quantum group.
\end{rmk}

The algebra $U_{\bm{v}}^{(b^{+}, b^{-})} (L\mathfrak{sl}_2)$ is doubly
graded. The ``horizontal'' grading $\hdeg$ is given by the adjoint
action of $\psi^{\pm}_{\mp b^{\pm}}$ (see Eqs.~\eqref{eq:8},
\eqref{eq:24}):
\begin{gather}
  \label{eq:29}
  \hdeg (e_n) = - \hdeg(f_n) = 1, \qquad \text{for } n \in
  \mathbb{Z},\\
  \hdeg(\psi^{\pm}_{\pm r}) =
  0, \qquad \text{for } r \in \mathbb{Z}_{\geq - b^{\pm}}.
\end{gather}
The ``vertical'' grading $\vdeg$ counts the mode number:
\begin{gather}
  \label{eq:30}
  \vdeg (e_n) = \vdeg(f_n) = n \qquad \text{for } n \in
  \mathbb{Z},\\
  \vdeg(\psi^{\pm}_{\pm r}) = \pm r\qquad \text{for } r \in \mathbb{Z}_{\geq - b^{\pm}}.
\end{gather}
We can introduce the (vertical) grading operator $d$ such that
\begin{equation}
  \label{eq:56}
  [d, g] = \mathrm{vdeg} (g)\, g, \qquad \text{for any } g \in U_{\bm{v}}^{(b^{+}, b^{-})} (L\mathfrak{sl}_2).
\end{equation}

\paragraph{Automorphisms.}
\label{sec:automorphisms}
The algebra $U_{\bm{v}}^b (L\mathfrak{sl}_2)$ has an automorphism
$\tau$:
\begin{align}
  \label{eq:23}
  \tau(e_n) &= e_{n-1},\qquad \text{for } n \in
  \mathbb{Z}\\
  \tau(f_n) &= f_{n+1},\qquad \text{for } n \in
  \mathbb{Z}\\
  \tau(\psi^{\pm}_{\pm r}) &= \psi^{\pm}_{\pm r}, \qquad \text{for } r
  \in \mathbb{Z}_{\geq - b^{\pm}}.\label{eq:54}
\end{align}
It is the shifted analogue of the translation element of the Lusztig's
affine braid group for the unshifted algebra $U_{\bm{v}}
(L\mathfrak{sl}_2)$.

\begin{rmk}
  Notice that, although $U_{\bm{v}}^{(b^{+}, b^{-})}(L
  \mathfrak{sl}_2)$ with the same $b = b_{+}+b_{-}$ are isomorphic,
  there is no canonical choice whether to identify them using $j_{+}$
  or $j_{-}$ isomorphisms. The two choices are related by the action
  of $\tau$ since $j_{-} = \tau \circ j_{+}$. 
\end{rmk}

In addition to $\tau$ there is a isomorphism $\lambda:
U_{\bm{v}}^{(b^{+}, b^{-})}(L \mathfrak{sl}_2) \to U_{\bm{v}}^{(b^{-}, b^{+})}(L \mathfrak{sl}_2)$ given by
\begin{align}
  \label{eq:27}
  \lambda(e_n) &= f_{-n},\\
  \lambda(f_n) &= e_{-n},\\
  \lambda(\psi^{\pm}_{\pm r}) &= \psi^{\mp}_{\mp r}.
\end{align}
As we have noticed earlier, the algebras $U_{\bm{v}}^{(b^{+},
  b^{-})}(L \mathfrak{sl}_2) \simeq U_{\bm{v}}^{(b^{-}, b^{+})}(L
\mathfrak{sl}_2) \simeq U_{\bm{v}}^{b^{+}+ b^{-}}(L \mathfrak{sl}_2)$
are all (non-canonically) isomorphic, so $\lambda$ can be thought of
as an automorphism of $U_{\bm{v}}^{b^{+}+ b^{-}}(L \mathfrak{sl}_2)$.

\paragraph{Levendorski type presentation.}
\label{sec:levend-type-pres}
To prove Theorem~\ref{sec:wall-drinf-twists} relating different
coproducts on $U_{\bm{v}}^b (L\mathfrak{sl}_2)$ we will need another
presentation of the algebra in terms of a finite number of generators
and relations. Such Levendorski type presentation was given explicitly
in~\cite{FT1} for antidominant (non-positive) shifts.
\begin{prop}[\cite{FT1}]
  \label{prop:levend-type-pres-1}
  Let $b \in \mathbb{Z}_{\leq 0}$ and fix $b_1, b_2 \in
  \mathbb{Z}_{\leq 0}$ such that $b_1 + b_2 = b$. The algebra
  $U_{\bm{v}}^b (L\mathfrak{sl}_2)$ is generated as an associative
  $\mathbb{C}(\bm{v})$-algebra by the finite generators $e_r$ with
  $b_2-1 \leq r \leq 0$, $f_s$ with $b_1 \leq s \leq 1$, $h_{\pm 1}$,
  and two invertible elements $\psi^{+}_0$, $\psi^{-}_b$ with
  relations
  \begin{align}
    \label{eq:22}
    \psi^{+}_0, \psi^{-}_b, h_{\pm 1} &\qquad
    \text{commuting with each other},\\
    e_{r+1} e_s - \bm{v}^2 e_r e_{s+1} &= \bm{v}^2 e_s e_{r+1} -
    e_{s+1} e_r,\\
    \bm{v}^2 f_{r+1} f_s - f_r f_{s+1} &= f_s f_{r+1} -
    \bm{v}^2 f_{s+1} f_r,\\
    \psi^{+}_0 e_r &= v^2 e_r \psi^{+}_0,\\
    \psi^{+}_0 f_r &= v^{-2} f_r \psi^{+}_0,\\ 
    \psi^{-}_b e_r &= v^{-2} e_r \psi^{-}_b,\\
    \psi^{-}_b f_r &= v^2 f_r \psi^{-}_b,\\
    [h_{\pm 1}, e_r] &= (\bm{v} + \bm{v}^{-1}) e_{r\pm 1},\\
    [h_{\pm 1}, f_r] &= -(\bm{v} + \bm{v}^{-1}) f_{r\pm 1},\\
    [e_r, f_s] &=
    \begin{cases}
      \psi^{+}_0 h_1, & \qquad \text{for } r+s=1,\\
      \psi^{-}_b h_{-1},& \qquad \text{for } r+s=b-1,\\
      \frac{\psi^{+}_0 - \delta_{b,0} \psi^{-}_b}{\bm{v}-\bm{v}^{-1}}& \qquad \text{for } r+s=0,\\
      \frac{-  \psi^{-}_b + \delta_{b,0} \psi^{+}_0
      }{\bm{v}-\bm{v}^{-1}}& \qquad \text{for } r+s=b,\\
      0 & \qquad \text{for } b<r+s<0,
    \end{cases},\label{eq:47}\\
[h_1,[f_1,[h_1,e_0]]]&=0,\\
[h_{-1},[e_{b_2 - 1},[h_{-1},f_{b_1}]]]&=0.
\end{align}
for all $r, s$ such that only the finite generators enter the
equations.
\end{prop}

\begin{rmk}
  For trivial shift $b=0$ Levendorski presentation is essentially
  the Drinfeld-Jimbo presentation of the loop quantum group
  $U_{\bm{v}}(L \mathfrak{sl}_2)$. More precisely, to get the standard
  loop quantum group one needs to impose the identification
  $\psi^{+}_0 \psi^{-}_0 = 1$, then the Chevalley generators are given
  by
  \begin{gather}
    \label{eq:46}
    E_1 = e_0, \qquad F_1 = f_0,\\
    E_0 = f_1 \psi_0^{-}, \qquad F_0 = \psi_0^{+} e_{-1},\\
    K = \psi^{+}_0,
  \end{gather}
  $h_{\pm 1}$ can then be identified with commutators of $E_i$ and
  $F_i$ using Eq.~\eqref{eq:47}.
\end{rmk}

\begin{rmk}
  For trivial shift $b=0$ there is also a extra involutive
  automorphism $\sigma$ of the algebra $U_{\bm{v}}(L \mathfrak{sl}_2)$
  \begin{equation}
    \label{eq:48}
    \sigma(E_i) = E_{1-i}, \qquad \sigma(F_i) = F_{1-i}, \qquad \sigma(K) = K^{-1},
  \end{equation}
  which corresponds to the automorphism of the $A_1^{(1)}$ Dynkin
  diagram. $\sigma$ and $\tau$ generate the extended Lusztig's affine
  braid group which in this case is just a free product:
  \begin{equation}
    \label{eq:49}
    \overline{\mathrm{Br}}_{A_1^{(1)}} = \langle \tau, \sigma| \sigma^2 = 1\rangle =
    \mathbb{Z} * \mathbb{Z}_2.
  \end{equation}
\end{rmk}

\paragraph{Shift homomorphisms.}
\label{sec:shift-homomorphisms}
There are two shift homomorphisms $i_e(a)$, $i_f(a)$ which lower the
shift of the algebra by one.
\begin{dfn}
  Let $a\in \mathbb{C}^{\times}$. The homomorphisms $i_{e,f}^{(a)}:
  U_{\bm{v}}^b(L \mathfrak{sl}_2) \to U_{\bm{v}}^{b-1}(L
  \mathfrak{sl}_2)$ are given by
  \begin{align}
    \label{eq:50}
    i_e^{(a)} (e(z)) &= \left( 1 - \frac{a}{z} \right)e(z),\\
    i_e^{(a)} (f(z)) &= f(z),\\
    i_e^{(a)} (\psi^{+}(z)) &= \left( 1 - \frac{a}{z} \right)
    \psi^{+}(z),\\
    i_e^{(a)} (\psi^{-}(z)) &= - \frac{a}{z} \left( 1 - \frac{z}{a} \right)
    \psi^{-}(z),
  \end{align}
  and
  \begin{align}
    \label{eq:51}
      i_f^{(a)} (e(z)) &= e(z),\\
    i_f^{(a)} (f(z)) &= \left( 1 - \frac{a}{z} \right)f(z),\\
    i_f^{(a)} (\psi^{+}(z)) &= \left( 1 - \frac{a}{z} \right)
    \psi^{+}(z),\\
    i_f^{(a)} (\psi^{-}(z)) &= - \frac{a}{z} \left( 1 - \frac{z}{a} \right)
    \psi^{-}(z).
  \end{align}
\end{dfn}

\begin{prop}[\cite{FT1}]
  \label{sec:shift-homomorphisms-1}
  The homomorphisms $i_{e,f}^{(1)}$ are injective.
\end{prop}
A small generalization shows that
Proposition~\ref{sec:shift-homomorphisms-1} also holds for any $a \in
\mathbb{C}^{\times}$. We will use the homomorphisms $i_{e,f}^{(a)}$ in
sec.~\ref{sec:coproducts} to extend our results from antidominant
(non-positive) shifts to general shifts.

\subsection{Two standard coproducts on
  $U_{\bm{v}}^b(L\mathfrak{sl}_2)$}
\label{sec:two-stand-copr}

\paragraph{Drinfeld type coproduct.}
\label{sec:drinf-type-copr}
Drinfeld coproduct $\Delta^{b_1, b_2}_{\mathrm{Dr}}$~\cite{FT1} on the
shifted algebra is naturally defined using Drinfeld presentation
(Definition~\ref{sec:drinf-pres-1}). It is written in terms of the
generating currents $e(z)$, $f(z)$ and $\psi^{\pm}(z)$.
\begin{dfn}
  Let $b_1, b_2 \in \mathbb{Z}$ be such that $b_1 + b_2 = b$.  The
  following formulas define a $\mathbb{C}(\bm{v})$-algebra
  homomorphism $\Delta^{b_1, b_2}_{\mathrm{Dr}}
  :U_{\bm{v}}^{b}(L\mathfrak{sl}_2) \to
  U_{\bm{v}}^{b_1}(L\mathfrak{sl}_2) \hat{\otimes}
  U_{\bm{v}}^{b_2}(L\mathfrak{sl}_2)$
\begin{align}
  \label{eq:5}
  \Delta^{b_1, b_2}_{\mathrm{Dr}}(e(z)) &= e(z) \otimes 1 +
  \psi^{-}(z) \otimes e(z),\\
  \Delta^{b_1, b_2}_{\mathrm{Dr}}(f(z)) &= f(z) \otimes \psi^{+}(z) +
  1\otimes f(z),\\
  \Delta^{b_1, b_2}_{\mathrm{Dr}}(\psi^{\pm}(z)) &= \psi^{\pm}(z) \otimes \psi^{\pm}(z).\label{eq:39}
\end{align}
The completion 
\end{dfn}
We will often omit the labels $b_1$, $b_2$ in the coproduct if their
values are clear from the context.
\begin{rmk}
  Each term in the expansion of the right hand sides of
  Eqs.~\eqref{eq:5},~\eqref{eq:39} in $z$ contains an infinite sum of
  tensor products of generators. The image of the homomorphism
  $\Delta^{b_1, b_2}_{\mathrm{Dr}}$ therefore lies in
  the completion of the space $U_{\bm{v}}^{b_1}(L\mathfrak{sl}_2)
  \otimes U_{\bm{v}}^{b_2}(L\mathfrak{sl}_2)$ with respect to topology
  given by $U_{\geq k} \otimes U_{\leq k}$ where $U_{\geq k}$
  (resp.~$U_{\leq k}$) is the subalgebra with $\vdeg \geq k$
  (resp.~$\vdeg \leq k$).
\end{rmk}
\begin{rmk}
  One can avoid the completion by composing the coproduct with the
  scaling operator involving $\vdeg$ grading (see e.g.~sec.~6
  of~\cite{H}). However, the price to pay is that the coassociativity
  of the coproduct needs to be appropriately modified.
\end{rmk}

Drinfeld coproduct is evidently invariant under the automorphism
$\tau$ defined by Eqs.~\eqref{eq:23}--\eqref{eq:54} in the following
sense:
\begin{equation}
  \label{eq:53}
  \tau^{-1} \otimes \tau^{-1} (\Delta_{\mathrm{Dr}}^{b_1,b_2}(\tau
  (g))) = \Delta_{\mathrm{Dr}}^{b_1,b_2}(g), \qquad \text{for any } g
  \in U_{\bm{v}}^b(L\mathfrak{sl}_2).
\end{equation}
\begin{rmk}
  For trivial shifts $\Delta_{\mathrm{Dr}}^{0,0}$ defines a
  topological coproduct (now without any abuse of terminology, since
  the shift stays trivial) on the loop quantum group
  $U_{\bm{v}}(L\mathfrak{sl}_2)$. In this case there is an additional
  automorphism $\sigma$ (see Eq.~\eqref{eq:48}) which \emph{does not}
  leave $\Delta_{\mathrm{Dr}}^{0,0}$ invariant.
\end{rmk}

\paragraph{Drinfeld-Jimbo type coproduct. }
\label{sec:drinfeld-jimbo-type}
In addition to the Drinfeld type coproduct $\Delta^{b_1,
  b_2}_{\mathrm{Dr}}$, in~\cite{FT1} an analogue of the Drinfeld-Jimbo
coproduct $\Delta^{b_1, b_2}_{\mathrm{DJ}}$ for shifted loop quantum
algebra was introduced.  It is most compactly written for antidominant
shifts in terms of the Levendorski type
presentation~\ref{prop:levend-type-pres-1}.

\begin{thm}[\cite{FT1}]
  \label{sec:drinfeld-jimbo-type-1}
  Let $b \in \mathbb{Z}_{\leq 0}$ and let $b_1, b_2 \in
  \mathbb{Z}_{\leq 0}$ be such that $b_1 + b_2 = b$. The following
  formulas define a $\mathbb{C}(\bm{v})$-algebra homomorphism
  $\Delta_{\mathrm{DJ}}^{b_1, b_2}:U_{\bm{v}}^{b}(L\mathfrak{sl}_2) \to
  U_{\bm{v}}^{b_1}(L\mathfrak{sl}_2) \otimes
  U_{\bm{v}}^{b_2}(L\mathfrak{sl}_2)$:
  \begin{align}
    \label{eq:31}
    \Delta_{\mathrm{DJ}}^{b_1, b_2}(e_r) &= 1 \otimes e_r , \qquad
    \text{for} \quad b_2 \leq r \leq -1,\\
    \Delta_{\mathrm{DJ}}^{b_1, b_2}(f_s) &= f_s \otimes 1, \qquad
    \text{for} \quad b_1+1 \leq s \leq 0,\label{eq:99}\\
    \Delta_{\mathrm{DJ}}^{b_1, b_2}(e_0) &= e_0 \otimes \psi_0^{+} + 1
    \otimes e_0,\\
    \Delta_{\mathrm{DJ}}^{b_1, b_2}(f_1) &= f_1 \otimes 1 + \psi_0^{+}
    \otimes f_1,\\
    \Delta_{\mathrm{DJ}}^{b_1, b_2}(e_{b_2 - 1}) &= e_{-1} \otimes
    \psi_{b_2}^{-} + 1
    \otimes e_{b_2 -1},\\
    \Delta_{\mathrm{DJ}}^{b_1, b_2}(f_{b_1}) &= f_{b_1} \otimes 1 +
    \psi_{b_1}^{-}
    \otimes f_0,\\
    \Delta_{\mathrm{DJ}}^{b_1, b_2}(\psi^{+}_0) &= \psi^{+}_0 \otimes
    \psi^{+}_0,\\
    \Delta_{\mathrm{DJ}}^{b_1, b_2}(\psi^{-}_{b_1 + b_2}) &= \psi^{-}_{b_1} \otimes \psi^{-}_{b_2},\\
    \Delta_{\mathrm{DJ}}^{b_1, b_2}(h_1) &= h_1 \otimes 1 + 1 \otimes
    h_1 - (\bm{v}^2 - \bm{v}^{-2}) e_0 \otimes f_1,\\
    \Delta_{\mathrm{DJ}}^{b_1, b_2}(h_{-1}) &= h_{-1} \otimes 1 + 1
    \otimes h_{-1} + (\bm{v}^2 - \bm{v}^{-2}) e_{-1} \otimes f_0.\label{eq:65}
  \end{align}
\end{thm}

To extend Definition~\ref{sec:drinfeld-jimbo-type-1} to general shifts
$b_1$, $b_2$~\cite{FT1} use the shift maps $i^{(1)}_{e,f}$ and their
injectivity.

\begin{thm}[~\cite{FT1}]
  Let $b_1, b_2 \in \mathbb{Z}$ and $b=b_1+b_2$. There exists a unique
  homomorphism $\Delta_{\mathrm{DJ}}^{b_1, b_2}$ such that
  \begin{equation}
    \label{eq:55}
    (i_f^{(1)})^r \otimes (i_e^{(1)})^s \Delta_{\mathrm{DJ}}^{b_1,
      b_2} (g) = \Delta_{\mathrm{DJ}}^{b_1-r, b_2-s} ((i_f^{(1)})^r
    (i_e^{(1)})^s (g)), \qquad \text{for any } g \in U_{\bm{v}}^b(L \mathfrak{sl}_2),
  \end{equation}
  and for any $r,s \in \mathbb{Z}_{\geq 0}$ such that $b_1 - r \leq
  0$, $b_2 - s \leq 0$.
\end{thm}

As with the Drinfeld coproduct we will omit the labels $b_1$, $b_2$ in
the coproduct if their values are clear from the context.

\begin{rmk}
  \label{sec:drinfeld-jimbo-type-2}
  As noted in~\cite{FT1}, the coproduct $\Delta_{\mathrm{DJ}}^{b_1,
    b_2}$ is coassociative, i.e.\
  \begin{equation}
    \label{eq:34}
    (\Delta_{\mathrm{DJ}}^{b_1,
      b_2} \otimes 1) \Delta_{\mathrm{DJ}}^{b_1+b_2,
      b_3} (g) = (1 \otimes \Delta_{\mathrm{DJ}}^{b_2,
      b_3}) \Delta_{\mathrm{DJ}}^{b_1, b_2+
      b_3} (g),
  \end{equation}
  only when the middle shift $b_2$ in the triple tensor product of the
  algebras is antidominant (non-negative), $b_2 \leq 0$.
\end{rmk}

The Drinfeld-Jimbo type coproduct \emph{is not} invariant under the
automorphism $\tau$ (see Eqs.~\eqref{eq:23}--\eqref{eq:54}), and we
will use this fact to define the family of coproducts on the shifted
algebra.

For trivial shift the Drinfeld-Jimbo type coroduct
$\Delta_{\mathrm{DJ}}^{0,0}$ coincides with the standard
Drinfeld-Jimbo coproduct on the unshifted algebra
$U_{\bm{v}}(L\mathfrak{sl}_2)$. It \emph{is} invariant under the
additional automorphism $\sigma$ (defined by Eq.~\eqref{eq:48}).

\section{Family of coproducts and $R$-matrices for
  $U_{\bm{v}}^b(L\mathfrak{sl}_2)$}
\label{sec:coproducts}

In this section we propose a family of coproducts on
$U_{\bm{v}}^b(L\mathfrak{sl}_2)$ which are parametrized by oriented
hyperplanes (rays) in the root space $\mathfrak{h}^{*} = \mathbb{R}^2$
of $A_1^{(1)}$ (with special rule for rays of infinite slope), and
which transform naturally under the automorphisms of the algebra. Some
of these coproducts involve infinite series of terms, and therefore
take values in topological completions. The family includes both
Drinfeld type and Drinfeld-Jimbo type coproducts from
sec.~\ref{sec:two-stand-copr} as special cases.

In sec.~\ref{sec:coproducts-chambers} we introduce three naturally
isomorphic families of objects:
\begin{enumerate}
\item positive root sets $\mathbf{\Delta}_{+}$ on $A^{(1)}_1$ root
  system $\mathbf{\Delta}$;

\item Borel subalgebras $\mathcal{B}_{\vartheta}$ in the shifted loop
  quantum group $U_{\bm{v}}^b(L\mathfrak{sl}_2)$;

\item coproducts $\Delta^{b_1,b_2}_{\vartheta}$ on
  $U_{\bm{v}}^b(L\mathfrak{sl}_2)$.
\end{enumerate}
We show that most of the objects in all three families are
parametrised by oriented hyperplanes (rays) in $\mathfrak{h}^{*} =
\mathbb{R}^2$, i.e.~by a circle $S^1$ which we identify as the moduli
space $\mathcal{M}$. More precisely, one needs to add to $\mathcal{M}$
four extra points corresponding to rays of infinite slope, which
yields the extended moduli space~$\overline{\mathcal{M}}$ of
coproducts. We identify the rays passing through $A_1^{(1)}$ roots as
walls $w_{\vartheta}$ which partition $\overline{\mathcal{M}}$ into an
infinite set of chambers $\{\mathcal{C}_\vartheta\}$, each of which is
associated to a positive root system, a Borel subalgebra and to a
coproduct on the shifted algebra. We also define the consistent action
of the automorphism $\tau$ (defined by
Eqs.~\eqref{eq:23}--\eqref{eq:54}) on all three families of objects.

The sense of locality that this picture gives to our family of
coproduct turns out to be natural algebraically. In
sec.~\ref{sec:walls-drinf-twists} we prove that coproducts from
neighbouring chambers $\mathcal{C}_{\vartheta-\epsilon}$ and
$\mathcal{C}_{\vartheta+\epsilon}$ are related by a Drinfeld twist
$F_{\vartheta}$ associated to the ``root wall'' $w_{\vartheta}$
separating the two chambers.

For each coproduct in our family it is natural to ask if there exists
an analogue of the universal $R$-matrix --- an element of the tensor
square of the algebra (topologically completed, since it involves
infinite sums of generators), conjugation with which, inverts the
order of the tensor factors in the coproduct. In
sec.~\ref{sec:r-matrices} we describe the corresponding ``shifted
universal $R$-matrices'' --- the quotation marks appear because the
resulting transformation is not purely a conjugation with an element
of the tensor square of the algebra, but also involves an action of
the algebra automorphism.

In the next section (sec.~\ref{sec:repr-shift-quant}) we will evaluate
the universal objects introduced in this section (coproducts, Drinfeld
twists, $R$-matrices) in a certain class of representations of the
shifted algebra. In later sections
(sec.~\ref{sec:wall-cross-mathc},~\ref{sec:schur-index-from}) we will
show that these evaluations can be used to describe wall-crossing in
gauge theories and bispectral duality in open Toda integrable systems.

\subsection{Chambers and coproducts}
\label{sec:coproducts-chambers} 

Coproducts in the family that we will describe are in one-to-one
correspondence with positive root sets inside the $A^{(1)}_1$ root
system $\mathbf{\Delta}$, which in turn correspond to Borel
subalgebras in the shifted loop quantum group, and to chambers in the
extended moduli space $\overline{\mathcal{M}}$ of oriented hyperplanes
in $\mathfrak{h}^{*}$. We begin by recalling the definition of
positive root sets and their classification according
to~\cite{JK}. Then we consider extended moduli space
$\overline{\mathcal{M}}$ of oriented hyperplanes and the natural map
from a hyperplane to a positive root set. Finally, we define Borel
subalgebras and coproducts corresponding to positive root sets, and,
therefore, to chambers in the moduli space.

From the technical point of view, we build our family of coproducts
$\Delta_{\vartheta}^{b_1, b_2}$ for $\vartheta \in
\mathcal{C}_{\vartheta} \subset \overline{\mathcal{M}}$ by twisting
the two known coproducts $\Delta_{\mathrm{Dr}}^{b_1, b_2}$ and
$\Delta_{\mathrm{DJ}}^{b_1, b_2}$ on $U_{\bm{v}}^b(L \mathfrak{sl}_2)$
(see sec.~\ref{sec:two-stand-copr}) and their opposites by powers of
the automorphism $\tau$ of the algebra.

\paragraph{Positive root sets in $\mathbf{\Delta}$.}
\label{sec:walls-chambers}
\begin{dfn}
  A positive root set $\mathbf{\Delta}_{+}$ is a subset of
$\mathbf{\Delta}$ such that:
\begin{enumerate}
\item if $\alpha, \beta \in \mathbf{\Delta}_{+}$ and $\alpha+\beta \in \mathbf{\Delta}$,
  then $\alpha+ \beta \in \mathbf{\Delta}_{+}$,
  \item $\mathbf{\Delta} \backslash \mathbf{\Delta}_{+} = - \mathbf{\Delta}_{+} $.
\end{enumerate}
\end{dfn}
Positive root sets for affine root systems have been classified
in~\cite{JK}. In the case of $A^{(1)}_1$ root system there are two
types of positive root sets which we call \emph{real} and
\emph{asymptotic.} Real positive root sets will correspond to
coproducts on $U_q^b(L \mathfrak{sl}_2)$ while asymptotic ones will
correspond to topological coproducts involving infinite sums of modes
of the generating currents.

\begin{dfn}
  The real positive root sets are
\begin{align}
  \label{eq:16}
  \mathbf{\Delta}_{+}^{(1, n)} &= \{ \alpha_1 + (n+k) \delta,
  -\alpha_1 + (-n+k+1)\delta, k\delta| k \in \mathbb{Z}_{\geq 0}\},
  \qquad \text{for } n \in \mathbb{Z},\\
    \mathbf{\Delta}_{+}^{(-1, n)} &= \{ - \alpha_1 + (n-k) \delta,
  \alpha_1 + (-n-k-1)\delta, - k\delta| k \in \mathbb{Z}_{\geq 0}\},
  \qquad \text{for }  n \in \mathbb{Z}.
\end{align}
 The four asymptotic positive root sets are:
\begin{align}
  \label{eq:21}
  \mathbf{\Delta}_{+}^{(1, +\infty)} &= \{- \alpha_1 + k \delta, l
  \delta| k \in \mathbb{Z}, l \in \mathbb{Z}_{\geq 0}  \},\\
  \mathbf{\Delta}_{+}^{(1, -\infty)} &= \{\alpha_1 + k \delta, l
  \delta| k \in \mathbb{Z}, l \in \mathbb{Z}_{\geq 0}\},\\
  \mathbf{\Delta}_{+}^{(-1, +\infty)} &= \{-\alpha_1 + k \delta, -l
  \delta| k \in \mathbb{Z}, l \in \mathbb{Z}_{\geq 0}\},\\
  \mathbf{\Delta}_{+}^{(-1, -\infty)} &= \{\alpha_1 + k \delta, -l
  \delta| k \in \mathbb{Z}, l \in \mathbb{Z}_{\geq 0}\}.
\end{align}
\end{dfn}
Before we introduce the identification between the positive root sets
and coproducts on $U^b_{\bm{v}}(L \mathfrak{sl}_2)$ let us give a more
geometric interpretation of the choice of the positive root sets and
identify real sets with chambers in the oriented hyperplane moduli
space $\mathcal{M}$. We will then extend the hyperplane moduli space
to $\overline{\mathcal{M}}$ by adding the points corresponding to the
asymptotic positive root sets.

\begin{figure}[h]
  \centering
  \includegraphics{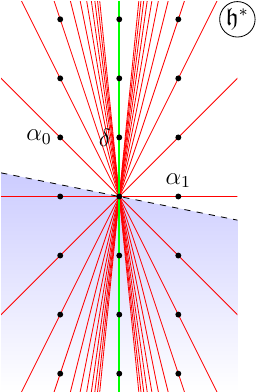}
  \caption{$A_1^{(1)}$ root system (black dots) with the simple roots
    $\alpha_0$, $\alpha_1$ and the elementary imaginary
    root~$\delta$. Vertical and horizontal directions are identified
    with the gradings $(\mathrm{hdeg}, \mathrm{vdeg})$ on
    $U_{\bm{v}}^b(L \mathfrak{sl}_2)$. An example of an irrational
    oriented hyperplane $H_{-\epsilon}$ ($0<\epsilon \ll 1$) is
    denoted by the dashed line. The roots lying in the unshaded region
    form the positive root set $\mathbf{\Delta}_{-\epsilon}^{+}$. The
    Drinfeld current modes corresponding to these roots generate Borel
    subalgebra $\mathcal{B}_{-\epsilon}$. Rational hyperplanes
    corresponding to soft walls are shown in red, the hard walls are
    in green.}
  \label{fig:1}
\end{figure}

\begin{figure}[h]
  \centering
  \includegraphics{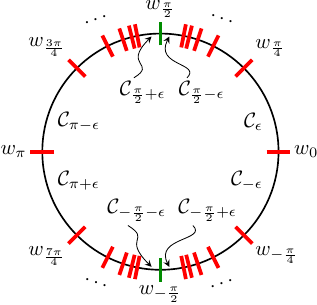}
  \caption{Soft (red) and hard (green) walls $w_{\vartheta}$ in the
    extended moduli space $\overline{\mathcal{M}}$ of oriented
    hyperplanes. Real chambers $\mathcal{C}_{\vartheta}$ lie between
    soft walls. Asymptotic chambers $\mathcal{C}_{\pm
      \frac{\pi}{2} \pm \epsilon}$ bordering the hard walls are
    indicated by arrows.}
  \label{fig:2}
\end{figure}

\paragraph{Hyperplanes, walls and chambers.}
\label{sec:hyperpl-walls-chamb}
A hyperplane $H \subset \mathfrak{h}^{*}$ splits $\mathfrak{h}^{*}$
into two half-spaces. We call an oriented hyperplane a hyperplane $H$
together with the choice of the half-space in $\mathfrak{h}^{*}$; we
call the chosen half-space positive. The moduli space $\mathcal{M}$ of
oriented hyperplanes is
$\mathfrak{h}/\mathbb{R}_{>0}^{\times}$. Identifying $\mathfrak{h}$
with $\mathbb{R}^2$ we have $\mathcal{M} = S^1$ and denote an oriented
hyperplane by $H_{\vartheta}$ where $\vartheta \in S^1$ can be thought
as the angle between the hyperplane and the $\alpha_1$ direction with
$\alpha_1 + \delta$ having the angle $\frac{\pi}{4}$. We choose the
sign of $\vartheta$ so that $\alpha_1$ is not in the positive
half-space for small positive $\vartheta$ (see
Fig.~\ref{fig:1},~\ref{fig:2}).

We call a hyperplane $H \subset \mathfrak{h}^{*}$ irrational if $H
\cap \mathbf{\Delta} = \varnothing$ and rational otherwise. We call
the locus corresponding to a rational oriented hyperplane
$H_{\vartheta}$ in $\mathcal{M}$ a \emph{wall} $w_{\vartheta}$.  Every
root $\alpha \in \mathbf{\Delta}$ gives rise to a wall. We call a wall
$w_{\vartheta}$ \emph{soft} if for the corresponding rational
hyperplane $H_{\vartheta} \cap \mathbf{\Delta}$ is finite, and
\emph{hard} otherwise. We call connected components of
$\mathcal{M} \backslash \bigcup_{\vartheta} w_{\vartheta}$ \emph{real
  chambers.} We label a real chamber by any point inside it, e.g.\ we
write $\mathcal{C}_{-\epsilon}$ or $\mathcal{C}_{\frac{\pi}{4} -
  \epsilon}$ (where by $\epsilon$ we denote an infinitesimal positive
number) interchangeably for the chamber $\left( - \frac{\pi}{4},0
\right)$.

One can see that an irrational oriented hyperplane defines a positive
root set. Indeed, to an irrational $H_{\vartheta}$ one can associate
the set $\mathbf{\Delta}_{+}^{\vartheta}$ of roots in the positive
half-space with respect to $H_{\vartheta}$ which is manifestly a
positive root set. Moreover, $\mathbf{\Delta}_{+}^{\vartheta}$ is
constant in each chamber, so it gives a well-defined map from chambers
in $\mathcal{M}$ to positive root sets. Explicitly we have the
following map:
\begin{align}
  \label{eq:25}
  \mathbf{\Delta}_{+}^{\arctg (n) - \epsilon} &=
  \mathbf{\Delta}_{+}^{(1,n)}, \qquad \text{for }  n \in \mathbb{Z}\\
  \mathbf{\Delta}_{+}^{\pi - \arctg (n) - \epsilon} &=
  \mathbf{\Delta}_{+}^{(-1,n)} \qquad \text{for }  n \in \mathbb{Z}.\label{eq:26}
\end{align}

From Eq.~\eqref{eq:25},~\eqref{eq:26} we see that real chambers map to
real positive root sets. To account for the asymptotic positive root
sets we add four extra points to the moduli space $\mathcal{M}$ and
call them \emph{asymptotic chambers} $\mathcal{C}_{\pm \frac{\pi}{2}
  \pm \epsilon}$. They live on each side of the hard walls where the
set of soft walls has accumulation points (see Fig.~\ref{fig:2}),
i.e.\ they correspond to one-sided limits $\vartheta \to \pm
\frac{\pi}{2} \pm 0$. We call the resulting extended moduli space
$\overline{\mathcal{M}}$. To conform with the chamber notation we
introduce the following alternative labels for the asymptotic positive
root sets
\begin{align}
  \label{eq:28}
  \mathbf{\Delta}_{+}^{
    \frac{\pi}{2} \pm \epsilon} &:= \mathbf{\Delta}_{+}^{(\mp 1, + \infty)},\\
  \mathbf{\Delta}_{+}^{
    -\frac{\pi}{2} \pm \epsilon} &:= \mathbf{\Delta}_{+}^{(\pm 1, - \infty)}.
\end{align}

We can introduce a natural action of the automorphism $\tau$ on the
root space $\mathbf{\Delta}$ by its action on the gradings
$(\mathrm{hdeg}, \mathrm{vdeg})$ of the modes of the Drinfeld
currents:
\begin{equation}
  \label{eq:57}
  \tau(\alpha_1) = \alpha_1 - \delta, \qquad \tau(\delta) = \delta.
\end{equation}
This induces the action of $\tau$ on the positive root sets:
\begin{align}
  \label{eq:58}
  \tau (\mathbf{\Delta}_{+}^{\arctg (n) - \epsilon}) &= \mathbf{\Delta}_{+}^{\arctg (n-1) - \epsilon},\\
  \tau (\mathbf{\Delta}_{+}^{\pi-\arctg (n) - \epsilon}) &= \mathbf{\Delta}_{+}^{\pi-\arctg (n+1) - \epsilon},\\
  \tau (\mathbf{\Delta}^{\pm \frac{\pi}{2} \pm \epsilon}) &=
  \mathbf{\Delta}^{\pm \frac{\pi}{2} \pm \epsilon}.\label{eq:59}
\end{align}

Eqs.~\eqref{eq:57} induce the action of $\tau$ on the (extended)
moduli space $\overline{\mathcal{M}}$:
\begin{equation}
  \label{eq:35}
  \tau: \vartheta \mapsto \arctg( -1 + \tg \vartheta),
\end{equation}
and, as we will see below, on the Borel subalgebras and coproducts.

\paragraph{Borel subalgebras corresponding to positive root sets.}
\label{sec:borel-subalg-corr}

\begin{dfn}
  \label{sec:borel-subalg-corr-1}
  Let $\mathbf{\Delta}_{+}$ be a positive root set. The corresponding
  Borel subalgebra $\mathcal{B}_{\mathbf{\Delta}_{+}} \subset
  U_{\bm{v}}^b(L \mathfrak{sl}_2)$ is generated by the Drinfeld
  current modes $g=e_n , f_n, \psi^{\pm}_r \in U_{\bm{v}}^b(L
  \mathfrak{sl}_2)$ such that $\mathrm{hdeg}(g)\, \alpha_1 +
  \mathrm{vdeg}(g)\, \delta \in \mathbf{\Delta}_{+}$.
\end{dfn}

Using Definition~\ref{sec:borel-subalg-corr-1} and
Eqs.~\eqref{eq:25}--\eqref{eq:28} we can associate to a point
$\vartheta \in \overline{\mathcal{M}}$ a Borel subalgebra
$\mathcal{B}_{\mathbf{\Delta}_{+}^{\vartheta}}$ which we abbreviate by
$\mathcal{B}_{\vartheta}$. The action of $\tau$ on the positive root
sets~\eqref{eq:58}--\eqref{eq:59} and on $\overline{\mathcal{M}}$ is
consistent with its action on the Borel subalgebras induced from the
action on~$U_{\bm{v}}^b(L \mathfrak{sl}_2)$.

\paragraph{Family of coproducts.}
\label{sec:twist-copr-autom}
We will define a family of coproducts $\Delta_{\vartheta}^{b_1, b_2}$
for $\vartheta \in \overline{\mathcal{M}} \backslash
\bigcup_{\vartheta} w_{\vartheta} $ starting from the two known
coproducts defined in sec.~\ref{sec:two-stand-copr}. As we have
mentioned in sec.~\ref{sec:two-stand-copr}, Drinfeld-Jimbo type
coproducts are not invariant under the action of the automorphism
$\tau$, so we use the orbit of $\Delta_{\mathrm{DJ}}^{b_1, b_2}$ under
this action to define the family of coproducts
$\Delta_{\vartheta}^{b_1, b_2}$.
\begin{dfn}
  \label{sec:family-coproducts}
  Set $\Delta_{-\epsilon}^{b_1, b_2} := \Delta_{\mathrm{DJ}}^{b_1,
    b_2}$. Let $\Delta_{\vartheta}^{b_1, b_2}$ with $\vartheta \in
  \overline{\mathcal{M}} \backslash \bigcup_{\vartheta} w_{\vartheta}
  $ be constant in every chamber $\mathcal{C}_{\vartheta}$ of the
  extended moduli space and define
\begin{align}
  \label{eq:33}
  \Delta_{\arctg(n)-\epsilon} (g)&:= \tau^{-n} \otimes \tau^{-n}
  \Delta_{ -\epsilon}^{b_1, b_2}
  (\tau^n(g)),\\
  \Delta_{-\frac{\pi}{2}-\epsilon}^{b_1,b_2}(g) &:=   \Delta_{\mathrm{Dr}}^{b_1,b_2}(g),\\
  \Delta_{\vartheta+\pi}^{b_1,b_2}(g) &:=
  (\Delta_{\vartheta}^{b_2,b_1})^{\mathrm{op}}(g),\label{eq:18}
\end{align}
for any $n \in \mathbb{Z}$, $\vartheta \in \overline{\mathcal{M}} $,
and $g \in U_{\bm{v}}^b(L
\mathfrak{sl}_2)$. Eqs.~\eqref{eq:33}--\eqref{eq:18} define the
coproduct for all $\vartheta$ except a pair of opposite asymptotic
chambers $\mathcal{C}_{\pm \frac{\pi}{2}+\epsilon}$; we define the
coproduct there as:
\begin{align}
  \label{eq:19}
   \Delta^{b_1, b_2}_{- \frac{\pi}{2} + \epsilon}(e(z)) &:= e(z) \otimes \psi^{+}(z) +
  1 \otimes e(z),\\
  \Delta^{b_1, b_2}_{- \frac{\pi}{2} + \epsilon}(f(z)) &:= f(z) \otimes 1 +
  \psi^{-}(z)\otimes f(z),\\
  \Delta^{b_1, b_2}_{- \frac{\pi}{2} + \epsilon}(\psi^{\pm}(z)) &:= \psi^{\pm}(z) \otimes \psi^{\pm}(z).\label{eq:32}
\end{align}
\end{dfn}

\begin{rmk}
  Remark~\ref{sec:drinfeld-jimbo-type-2} applies also to the
  coproducts $\Delta^{b_1,b_2}_{\arctg(n)-\epsilon}$ and $\Delta^{b_1,b_2}_{\pi +
    \arctg(n)-\epsilon}$ corresponding to the real chambers: they are
  coassociative only when the middle shift in a triple tensor
  product is antidominant.
\end{rmk}

\begin{rmk}
  Similarly to the Drinfeld type coproduct, coproducts
  $\Delta^{b_1,b_2}_{\pm \frac{\pi}{2} \pm \epsilon}$ corresponding to
  the asymptotic chambers and asymptotic positive root sets require a
  topological completion.
\end{rmk}

The action of $\tau$ on the extended moduli space
$\overline{\mathcal{M}}$ (Eq.~\eqref{eq:35}) is consistent with its
natural action on the family of coproducts indexed by the points of
$\overline{\mathcal{M}}$:
\begin{equation}
  \label{eq:60}
  \Delta_{\tau(\vartheta)}^{b_1, b_2}(g) = (\tau \otimes \tau)
  \Delta_{ \vartheta}^{b_1, b_2}
  (\tau^{-1}(g)),
\end{equation}
for any $\vartheta \in \overline{\mathcal{M}} $, and $g \in
U_{\bm{v}}^b(L \mathfrak{sl}_2)$.

\paragraph{Coproducts corresponding to Borel subalgebras.}
\label{sec:copr-corr-borel}

The family of coproducts $\Delta_{\vartheta}^{b_1,b_2}$ is consistent
with the family of Borel subalgebras $\mathcal{B}_{\vartheta}$ from
Definition~\ref{sec:borel-subalg-corr-1} in the following sense.
\begin{prop}
  Let $b_1, b_2 \in \mathbb{Z}_{\leq 0}$, $b=b_1+b_2$. Then
  $\mathcal{B}_{\vartheta} \subset U_{\bm{v}}^b(L \mathfrak{sl}_2)$ is
  a sub-bialgebra of $U_{\bm{v}}^b(L \mathfrak{sl}_2)$ with respect to
  the coproduct $\Delta_{\vartheta}^{b_1,b_2}$.
\end{prop}
\begin{proof}
  For $\vartheta$ in real chambers this follows from the property of
  $\Delta_{\mathrm{DJ}}^{b_1,b_2}$ established in~\cite{FT1}. For
  $\vartheta$ in the four asymptotic chambers it can be checked
  directly.
\end{proof}

\begin{rmk}
  The asymptotic Borel subalgebras were used in a modification of the
  Drinfeld double construction of the shifted quantum affine algebras
  in~\cite{HN}.
\end{rmk}

\subsection{Walls and Drinfeld twists}
\label{sec:walls-drinf-twists}

In this section we prove that a pair of coproducts $\Delta^{b_1,
  b_2}_{\vartheta}$ corresponding to neighbouring chambers are related
to each other by a Drinfeld twist corresponding to the wall between
the chambers. We label the twist associated with wall $w_{\vartheta}$
by $F_{\vartheta}^{b_1, b_2} \in U^{b_1}_{\bm{v}}(L \mathfrak{sl}_2)
\hat{\otimes} U^{b_2}_{\bm{v}}(L \mathfrak{sl}_2)$. To lighten the
notation we will usually omit the labels $b_1, b_2$ on Drinfeld
twists.

\paragraph{On completions.}
\label{sec:completions}
The Drinfeld twists that we are going to introduce momentarily will be
given by infinite series in $U^{b_1}_{\bm{v}}(L \mathfrak{sl}_2)
\otimes U^{b_2}_{\bm{v}}(L \mathfrak{sl}_2)$. To make sense of these
series we will now introduce a family of filtrations
$\{U_{\vartheta}^{(k)}\}$ on Borel subalgebras
$\mathcal{B}_{\vartheta}$.

\begin{dfn}
  \label{sec:walls-drinf-twists-1}
  For $\vartheta \in \mathcal{M}$ define a filtration
  $U_{\vartheta}^{(k)} \subset \mathcal{B}_{\vartheta}$ given by
  \begin{equation}
    \label{eq:67}
    U_{\vartheta}^{(k)} = \{ g \in \mathcal{B}_{\vartheta} |
    \mathrm{vdeg}(g)\, \cos \vartheta -  \mathrm{hdeg}(g)\, \sin
    \vartheta > k \}
  \end{equation}
  for $k \in \mathbb{Z}_{\geq 0}$. Define the completion of the Borel
  subalgebra to be
  \begin{equation}
    \label{eq:68}
    \hat{\mathcal{B}}_{\vartheta} = \lim_{
      \begin{smallmatrix}
        \leftarrow\\
        k
      \end{smallmatrix}
    } \mathcal{B}_{\vartheta}/U^{(k)}_{\vartheta}.
  \end{equation}
  Define the completion of the tensor product of two opposite Borel
  subalgebras
  \begin{equation}
    \label{eq:69}
    \mathcal{B}_{\vartheta} \hat{\otimes} \mathcal{B}_{\vartheta+\pi} = \lim_{
      \begin{smallmatrix}
        \leftarrow\\
        k
      \end{smallmatrix}
    } \mathcal{B}_{\vartheta}/U^{(k)}_{\vartheta} \otimes
    \mathcal{B}_{\vartheta + \pi}/U^{(k)}_{\vartheta + \pi}.
  \end{equation}
\end{dfn}
Definition~\ref{sec:walls-drinf-twists-1} means that we consider a
series in $\hat{\mathcal{B}}_{\vartheta}$ to be convergent if for any
cutoff $L$ its graded components with grading $(\mathrm{hdeg},
\mathrm{vdeg})$ and $\mathrm{vdeg}\, \cos \vartheta - \mathrm{hdeg}\,
\sin \vartheta \leq L$ are finite-dimensional; similarly
for~$\mathcal{B}_{\vartheta} \hat{\otimes}
\mathcal{B}_{\vartheta+\pi}$.

\paragraph{Wall Drinfeld twists.}
\label{sec:wall-drinfeld-twists}

\begin{thm}
  \label{sec:wall-drinf-twists}
\begin{enumerate} Let $b_1, b_2 \in \mathbb{Z}$.
\item Let $\vartheta_{\pm} \in
  \mathcal{C}_{\vartheta_{\pm}}$ and let $\mathcal{C}_{\vartheta_{+}}$
  lie in the counterclockwise direction from $\mathcal{C}_{\vartheta_{-}}$
  separated from it by a soft wall $w_{\vartheta_{*}}$. Then we have
  \begin{equation}
    \label{eq:37}
    \Delta^{b_1, b_2}_{\vartheta_{+}}(g) = F_{\vartheta_{*}}^{b_1,
      b_2}     \Delta^{b_1, b_2}_{\vartheta_{-}}(g) (F_{\vartheta_{*}}^{b_1,
      b_2})^{-1} \qquad \text{for any} \quad g \in  U^b_{\bm{v}}(L \mathfrak{sl}_2),
  \end{equation}
  where the Drinfeld twists associated to soft walls $w_{\arctg(n)}$,
  $n \in \mathbb{Z}$, are given by
\begin{equation}
    \label{eq:36}
    F^{b_1, b_2}_{\arctg (n)} = \sum_{k \geq 0} \frac{(-1)^k(\bm{v} -
      \bm{v}^{-1})^{2k} \bm{v}^{k^2}}{(\bm{v}^2;\bm{v}^2)_k} e_n^k \otimes f_{-n}^k,
  \end{equation}
  and those associated to soft walls $w_{\arctg(n)+\pi}$ are 
  \begin{equation}
    \label{eq:61}
    F^{b_1, b_2}_{\arctg (n) + \pi} = (F^{b_2, b_1}_{\arctg (n)})^{\mathrm{op}}.
  \end{equation}
  We understand the infinite series in Eq.~\eqref{eq:36} in the
  completion $\mathcal{B}_{\vartheta'} \hat{\otimes}
  \mathcal{B}_{\vartheta'+\pi}$ for any $\vartheta' \in
  (\arctg(n)-\pi, \arctg(n))$.
  
\item The coproducts associated to asymptotic chambers are related to
  each other as follows. At the hard wall $w_{\frac{\pi}{2}}$
  we have:
  \begin{equation}
    \label{eq:42}
    \Delta^{b_1, b_2}_{\frac{\pi}{2} + \epsilon}(g) = (\tau^{-b_2}
    \otimes 1) \left(F_{\frac{\pi}{2}}^{b_1,
      b_2}     \Delta^{b_1, b_2}_{\frac{\pi}{2} - \epsilon}(g) (F_{\frac{\pi}{2}}^{b_1,
      b_2})^{-1} \right) \qquad \text{for any} \quad g \in  U^b_{\bm{v}}(L \mathfrak{sl}_2),      
  \end{equation}
  where
  \begin{equation}
    \label{eq:41}
    F^{b_1,b_2}_{\frac{\pi}{2}} = \bm{v}^{- \frac{1}{2} \log_{\bm{v}} \psi_0^{+}
      \otimes \log_{\bm{v}} \psi^{-}_{b_2}} \exp \left[ \sum_{n \geq
        1} \frac{(\bm{v} - \bm{v}^{-1})^2 n}{\bm{v}^{2n} -
        \bm{v}^{-2n}} h_n \otimes h_{-n} \right].
  \end{equation}
  At the hard wall $w_{-\frac{\pi}{2}}$ we have
  \begin{equation}
    \label{eq:43}
        \Delta^{b_1, b_2}_{-\frac{\pi}{2} + \epsilon}(g) = (1
    \otimes \tau^{-b_1}) \left(F_{-\frac{\pi}{2}}^{b_1,
      b_2}     \Delta^{b_1, b_2}_{-\frac{\pi}{2} - \epsilon}(g) (F_{-\frac{\pi}{2}}^{b_1,
      b_2})^{-1} \right) \qquad \text{for any} \quad g \in  U^b_{\bm{v}}(L \mathfrak{sl}_2),      
  \end{equation}
  where
  \begin{equation}
    \label{eq:44}
      F^{b_1,b_2}_{-\frac{\pi}{2}} = \bm{v}^{- \frac{1}{2} \log_{\bm{v}} \psi^{-}_{b_1}
      \otimes \log_{\bm{v}} \psi_0^{+}} \exp \left[ \sum_{n \geq
        1} \frac{(\bm{v} - \bm{v}^{-1})^2 n}{\bm{v}^{2n} -
        \bm{v}^{-2n}} h_{-n} \otimes h_n \right].
  \end{equation}
  We understand the logarithmic factors in
  Eqs.~\eqref{eq:41},~\eqref{eq:44} as operators acting by conjugation
  on $U_{\bm{v}}^{b_1}(L \mathfrak{sl}_2) \otimes U_{\bm{v}}^{b_2}(L
  \mathfrak{sl}_2)$. We understand the infinite series in
  Eq.~\eqref{eq:41} (resp.~Eq.~\eqref{eq:44}) in the completion
  $\mathcal{B}_{\vartheta'} \hat{\otimes}
  \mathcal{B}_{\vartheta'+\pi}$ for any $\vartheta' \in \left(
    -\frac{\pi}{2},\frac{\pi}{2} \right)$ (resp.~$ \left(
    \frac{\pi}{2},\frac{3\pi}{2} \right)$).

\item Coproducts in the asymptotic chambers are limits of the
  coproducts in the real chambers understood in the sense of the
  corresponding completion:
  \begin{align}
    \label{eq:62}
    \lim_{n \to + \infty} \Delta_{\arctg(n)-\epsilon}^{b_1, b_2}(g)
    &= \Delta_{\frac{\pi}{2}-\epsilon}^{b_1, b_2}(g) \in \mathcal{B}_{\vartheta'} \hat{\otimes}
    \mathcal{B}_{\vartheta'+\pi}, \qquad \text{for any } \vartheta' \in
    \left( - \frac{\pi}{2}, \frac{\pi}{2} \right),\\
    \lim_{n \to - \infty} \Delta_{\arctg(n)-\epsilon}^{b_1, b_2}(g)
    &= \Delta_{-\frac{\pi}{2}+\epsilon}^{b_1, b_2}(g) \in \mathcal{B}_{\vartheta'} \hat{\otimes}
    \mathcal{B}_{\vartheta'+\pi}, \qquad \text{for any } \vartheta' \in
    \left( \frac{\pi}{2}, \frac{3\pi}{2} \right),\label{eq:78}
  \end{align}
  for any $g \in  U^b_{\bm{v}}(L \mathfrak{sl}_2)$.
  
\item The Drinfeld twists transform covariantly under the automorphism
  $\tau$:
  \begin{equation}
    \label{eq:38}
    \tau \otimes \tau (F_{\vartheta}^{b_1,b_2}) = F_{\tau(\vartheta)}^{b_1,b_2}.
  \end{equation}
\end{enumerate}
\end{thm}
\begin{proof}
  \begin{enumerate}
  \item[4.] Explicit action~\eqref{eq:23}--\eqref{eq:54} of $\tau$ on
    the Drinfeld current modes shows that $F_{\pm \frac{\pi}{2}}^{b_1,
      b_2}$ is invariant under $\tau$ and that $F_{\arctg(n)}^{b_1,
      b_2}$ transforms as
    \begin{equation}
      \label{eq:66}
      \tau \otimes \tau (F_{\arctg(n)}^{b_1,
        b_2}) = F_{\arctg(n-1)}^{b_1,
      b_2}.
    \end{equation}
    Exchanging the factors in the tensor product takes care of the
    rest of the cases.
    
    \item[1.] Let $b_1, b_2 \in \mathbb{Z}_{\leq 0}$. Recall that by
    Eq.~\eqref{eq:33}
    \begin{equation}
      \label{eq:64}
      \Delta_{\frac{\pi}{4}-\epsilon}^{b_1, b_2}(g) = \tau^{-1} \otimes
      \tau^{-1} \Delta_{-\epsilon}^{b_1, b_2} (\tau(g)) = \tau^{-1} \otimes
      \tau^{-1} \Delta_{\mathrm{DJ}}^{b_1, b_2} (\tau(g)). 
    \end{equation}
    Using explicit formulas~\eqref{eq:31}--\eqref{eq:65} for the
    action of the Drinfeld-Jimbo coproduct $\Delta_{\mathrm{DJ}}^{b_1,
      b_2}$ on the Levendorski type generators of the shifted algebra
    and Eqs.~\eqref{eq:23}--\eqref{eq:54} for the action of the
    automorphism $\tau$ one can check that
    \begin{equation}
      \label{eq:63}
      \tau^{-1} \otimes
      \tau^{-1} \Delta_{-\epsilon}^{b_1, b_2} (\tau(g)) =
      F_0^{b_1, b_2}\Delta_{-\epsilon}^{b_1, b_2}(g) (F_0^{b_1, b_2})^{-1}
    \end{equation}
    for $F_0^{b_1, b_2}$ given by Eq.~\eqref{eq:36} and any element of
    the algebra $g$. Acting on both sides repeatedly by $\tau^{-1}
    \otimes \tau^{-1}$ one gets Eq.~\eqref{eq:37} for all walls
    $w_{\arctg (n)}$, $n \in \mathbb{Z}$. Exchanging the two tensor
    factors in the coproduct and Drinfeld twists one gets
    Eq.~\eqref{eq:37} for the rest of soft walls $w_{\arctg (n)+\pi}$,
    $n \in \mathbb{Z}$.

    For general $b_1, b_2$ we observe that $\tau$ commutes with
    $i_{e,f}^{(a)}$ and that
    \begin{equation}
      \label{eq:70}
      (i_f^{(1)})^r \otimes (i_e^{(1)})^s (F_{\arctg(n)}^{b_1, b_2}) = F_{\arctg(n)}^{b_1-r, b_2-s}.
    \end{equation}
    This together with the definition of the Drinfeld-Jimbo
    coproduct~\ref{sec:drinfeld-jimbo-type-1} this establishes
    Eq.~\eqref{eq:37} for all soft walls $\vartheta_{*}$ and any $b_1,
    b_2 \in \mathbb{Z}$.

  \item[2.] An explicit calculation using the definition of the
    asymptotic coproducts $\Delta_{\pm \frac{\pi}{2} \pm
      \epsilon}^{b_1, b_2}$ (Definition~\ref{sec:family-coproducts})
    shows that Eqs.~\eqref{eq:42} and~\eqref{eq:43} are valid.

  \item[3.] Assume for a moment that $b_1, b_2 \in \mathbb{Z}_{\leq
      0}$. An explicit calculation shows that for any given $N$ and
    any $\vartheta' \in \left( - \frac{\pi}{2}, \frac{\pi}{2} \right)
    $ there exists sufficiently large $n$ such that
    \begin{align}
      \label{eq:75}
      \Delta_{\arctg(n)-\epsilon}^{b_1, b_2} (e_0) = \sum_{k \geq
        -b_2} e_k \otimes \psi^{-}_{-k} + 1 \otimes e_0 \mod
      U^{(N)}_{\vartheta'} \otimes
      U^{(N)}_{\vartheta' + \pi},\\
      \Delta_{\arctg(n)-\epsilon}^{b_1, b_2} (f_0) = f_0 \otimes 1 +
      \sum_{k \geq 0} \psi^{+}_k \otimes e_{-k} \mod
      U^{(N)}_{\vartheta'} \otimes U^{(N)}_{\vartheta' + \pi},
    \end{align}
    so that
    \begin{align}
      \label{eq:76}
      \lim_{n \to +\infty} \Delta_{\arctg(n)-\epsilon}^{b_1, b_2}
      (e_0) &= \sum_{k \geq -b_2} e_k \otimes \psi^{-}_{-k} + 1
      \otimes e_0 = \Delta_{\frac{\pi}{2}-\epsilon}^{b_1, b_2} (e_0),\\
      \lim_{n \to +\infty} \Delta_{\arctg(n)-\epsilon}^{b_1, b_2}
      (f_0) &= f_0 \otimes 1 + \sum_{k \geq 0} \psi^{+}_k \otimes
      e_{-k}=\Delta_{\frac{\pi}{2}-\epsilon}^{b_1, b_2} (f_0).
    \end{align}
    Similarly for $\vartheta' \in \left( \frac{\pi}{2}, \frac{3\pi}{2}
    \right)$ we find
    \begin{align}
      \lim_{n \to -\infty} \Delta_{\arctg(n)-\epsilon}^{b_1, b_2}
      (e_0) &= \sum_{k \geq 0} e_{-} \otimes \psi^{+}_k + 1
      \otimes e_0 = \Delta_{-\frac{\pi}{2}+\epsilon}^{b_1, b_2} (e_0),\\
      \lim_{n \to -\infty} \Delta_{\arctg(n)-\epsilon}^{b_1, b_2}
      (f_0) &= f_0 \otimes 1 + \sum_{k \geq -b_1} \psi^{-}_{-k}
      \otimes e_k=\Delta_{-\frac{\pi}{2}+\epsilon}^{b_1, b_2}
      (f_0).  \label{eq:77}
    \end{align}

    Acting repeatedly on both sides of
    Eqs.~\eqref{eq:76},~\eqref{eq:77} with continuous function $\tau
    \otimes \tau$ we get Eqs.~\eqref{eq:62},~\eqref{eq:78} for
    antidominant $b_1$, $b_2$.

    To generalise Eqs.~\eqref{eq:62},~\eqref{eq:78} to arbitrary
    shifts $b_1$, $b_2$ we notice that asymptotic coproducts
    $\Delta_{\pm \frac{\pi}{2}}^{b_1, b_2} $ satisfy
    \begin{align}
      \label{eq:79}
      (i^{(a)}_f)^r \otimes (i^{(a)}_e)^s (\Delta_{\pm \left(
          \frac{\pi}{2} - \epsilon \right)}^{b_1, b_2} (g)) &=
      \Delta_{\pm \left(\frac{\pi}{2} -
          \epsilon \right)}^{b_1-r, b_2-s} ((i^{(a)}_f)^r (i^{(a)}_e)^s (g)),\\
         (i^{(a)}_e)^r \otimes (i^{(a)}_f)^s (\Delta_{\pm \left(
          \frac{\pi}{2} + \epsilon \right)}^{b_1, b_2} (g)) &=
      \Delta_{\pm \left(\frac{\pi}{2} +
          \epsilon \right)}^{b_1-r, b_2-s} ((i^{(a)}_f)^r
      (i^{(a)}_e)^s (g)),
      \label{eq:71}
    \end{align}
    for any $r,s \in \mathbb{Z}_{\geq 0}$ and any $b_1, b_2 \in
    \mathbb{Z}$. Acting on both sides of
    Eqs.~\eqref{eq:76},~\eqref{eq:77} with the shift homomorphisms
    $i_{e,f}^{(1)}$ and using Eqs.~\eqref{eq:79}, \eqref{eq:71} we get
    the limits for arbitrary shifts.
\end{enumerate}

\end{proof}

\begin{rmk}
  The completions that we use to define wall Drinfeld twists allow us
  to take ordered products of them over the walls within a sector in
  $\mathbb{R}^2$ which does not contain any half-plane.
\end{rmk}

\subsection{Universal $R$-matrices and orders of factorisation}
\label{sec:r-matrices}
In this section we use the wall Drinfeld twists from
Themrem~\ref{sec:wall-drinf-twists} and the geometry of the extended
moduli space $\overline{\mathcal{M}}$ to obtain factorised formulas
for the ``universal $R$-matrices'' $\mathcal{R}_{\vartheta}$
associated with coproducts~$\Delta^{b_1, b_2}_{\vartheta}$. This is a
shifted analogue of the Khoroshkin-Tolstoy formulas for universal
$R$-matrices of quantum affine algebras.

\paragraph{Khoroshkin-Tolstoy type factorization.}
\label{sec:khor-tolst-fact}
For a pair of points $\vartheta_{-}, \vartheta_{+} \in
\overline{\mathcal{M}}\backslash \bigcup_{\theta} w_{\vartheta} $
separated by a sequence of soft walls we can transform coproduct
$\Delta_{\vartheta_{-}}^{b_1, b_2}$ into $\Delta_{\vartheta_{+}}^{b_1,
  b_2}$ by applying wall Drinfeld twists sequentially. Let us
introduce a Drinfeld twist corresponding to such pair $(\vartheta_{+},
\vartheta_{-})$:
\begin{equation}
  \label{eq:74}
  F^{b_1, b_2}_{(\vartheta_{+}, \vartheta_{-})} := \prod^{\leftarrow}_{\vartheta_{-}<\vartheta_{*}<\vartheta_{+}}
  F^{b_1, b_2}_{\vartheta_{*}}.
\end{equation}
The product in Eq.~\eqref{eq:74} is understood as lying in the
completion $\mathcal{B}_{\vartheta} \hat{\otimes}
\mathcal{B}_{\vartheta+\pi}$ defined earlier with any $\vartheta \in
(\vartheta_{+}-\pi, \vartheta_{-})$. We have
\begin{equation}
  \label{eq:72}
  \Delta_{\vartheta_{+}}^{b_1, b_2}(g) = F^{b_1, b_2}_{(\vartheta_{+}, \vartheta_{-})} \Delta_{\vartheta_{-}}^{b_1, b_2}(g) \left(F^{b_1, b_2}_{(\vartheta_{+}, \vartheta_{-})}\right)^{-1}.
\end{equation}
The transformation of $F^{b_1, b_2}_{(\vartheta_{+}, \vartheta_{-})}$
under the action of $\tau$ is immediate
\begin{equation}
  \label{eq:80}
  \tau \otimes \tau (F^{b_1, b_2}_{(\vartheta_{+}, \vartheta_{-})}) = F^{b_1, b_2}_{(\tau(\vartheta_{+}), \tau(\vartheta_{-}))}.
\end{equation}
We can also cross the hard walls using the formulas~\eqref{eq:42},
\eqref{eq:43}.

\begin{rmk}
  One needs to be careful with the completions while multiplying
  Drinfeld twists. For $\vartheta_1 < \vartheta_2 < \vartheta_3$
  separated by soft walls the product of factors $F_{(\vartheta_{3},
    \vartheta_{2})} F_{(\vartheta_{2}, \vartheta_{1})}$ shall be
  understood in the completion $\mathcal{B}_{\theta'} \hat{\otimes}
  \mathcal{B}_{\vartheta' + \pi}$ with $\vartheta' \in
  (\vartheta_3-\pi, \vartheta_1)$.
\end{rmk}

In particular, if $\vartheta_{+} = \vartheta_{-} + \pi$ we get the
formula for the operator taking coproduct to its opposite:
  \begin{multline}
  \label{eq:73}
  (\Delta_{\vartheta}^{b_2, b_1}(g))^{\mathrm{op}} =\\
  = \Delta_{\vartheta + \pi}^{b_1, b_2}(g) = F^{b_1,
    b_2}_{\left(\vartheta+\pi, \frac{\pi}{2}\right)} (\tau^{-b_2}
  \otimes 1)\left( F^{b_1,b_2}_{\frac{\pi}{2}} F^{b_1,
      b_2}_{\left(\frac{\pi}{2}, \vartheta\right)}
    \Delta_{\vartheta}^{b_1, b_2}(g) \left(
      F^{b_1,b_2}_{\frac{\pi}{2}} F^{b_1, b_2}_{\left(\frac{\pi}{2},
          \vartheta\right)}\right)^{-1} \right)\left( F^{b_1,
      b_2}_{\left(\vartheta+\pi, \frac{\pi}{2}\right)}\right)^{-1}.
\end{multline}
\begin{rmk}
  The Drinfeld twists corresponding to soft walls in Eq.~\eqref{eq:73}
  should be understood in appropriate completions of the algebra. In
  fact, if we act with the $\tau^{-b_2} \otimes 1$ factor on $F^{b_1,
    b_2}_{\left(\frac{\pi}{2}, \vartheta\right)}$ the resulting twist
  cannot be understood in the same completion as the twist $F^{b_1,
    b_2}_{\left(\vartheta+\pi, \frac{\pi}{2}\right)}$. Their adjoint
  action on $\Delta_{\vartheta}^{b_1,
    b_2}(g)$ is still well-defined.

  As we will see below, another way to understand the product of
  Drinfeld twists in Eq.~\eqref{eq:73} is to factor out the twists for
  the first $(-b_2)$ walls, $F^{b_1, b_2}_0$,\ldots, $F^{b_1,
    b_2}_{\arctg(-b_2)}$ and to treat them as a separate
  transformations. The remaining product then is well-defined.
\end{rmk}

We also have a formula similar to Eq.~\eqref{eq:73} for the asymptotic
coproducts for example:
\begin{equation}
  \label{eq:105}
  (\Delta_{\frac{\pi}{2}-\epsilon}^{b_2, b_1}(g))^{\mathrm{op}} 
  = \Delta_{\frac{3\pi}{2} -\epsilon}^{b_1, b_2}(g) = F^{b_1,
    b_2}_{\left(\frac{3\pi}{2} ,\frac{\pi}{2}\right)} F^{b_1, b_2}_{\frac{\pi}{2}} (\tau^{-b_2} \otimes 1)
    (\Delta_{\frac{\pi}{2}-\epsilon}^{b_1, b_2}(g)) \left( F^{b_1,
        b_2}_{\frac{\pi}{2}} F^{b_1, b_2}_{\left(\frac{3\pi}{2} ,\frac{\pi}{2}\right)}\right)^{-1}.
\end{equation}

\paragraph{Twisting iterated coproducts.}
\label{sec:twist-iter-copr}
It is instructive to understand how the wall Drinfeld twists act on
iterated coproducts.
\begin{thm}
  \label{sec:twist-iter-copr-1}
  \begin{enumerate}
  \item Let $b_2, \ldots, b_{N-1} \in \mathbb{Z}_{<0}$. We have
  \begin{multline}
  \label{eq:20}
  (1 \otimes \cdots \otimes 1 \otimes \Delta^{b_{N-1},b_N}_{\arctg(n+1) -
    \epsilon} )  (1 \otimes  \Delta^{b_2, b_3+\ldots+b_N}_{\arctg(n+1) - \epsilon} )
  \Delta^{b_1,b_2+\ldots+ b_N}_{\arctg(n+1) - \epsilon}(g) =\\
  =F^{b_1,\ldots,b_N}_{\arctg(n)} (1 \otimes \cdots \otimes 1 \otimes \Delta^{b_{N-1},b_N}_{\arctg(n) -
    \epsilon} )  (1 \otimes  \Delta^{b_2, b_3+\ldots+b_N}_{\arctg(n) - \epsilon} )
  \Delta^{b_1,b_2+\ldots+ b_N}_{\arctg(n) - \epsilon}(g)
  (F^{b_1,\ldots,b_N}_{\arctg(n)})^{-1},
\end{multline}
where the iterated Drinfeld twist is given by
\begin{equation}
  \label{eq:100}
  F^{b_1,\ldots,b_N}_{\arctg(n)} = (F^{b_{N-1},b_N}_{\arctg(n)})^{(N-1,N)} \cdots (F^{b_2,b_3}_{\arctg(n)})^{(23)} 
  (F^{b_1,b_2}_{\arctg(n)})^{(12)},
\end{equation}
where the upper indices denote the tensor factor on which the Drinfeld
twists act.

\item Let $b_1, \ldots , b_N \in \mathbb{Z}$. We have
  \begin{multline}
    \label{eq:97}
    (1 \otimes \cdots \otimes 1 \otimes \Delta^{b_{N-1},b_N}_{
      \frac{\pi}{2} +
    \epsilon} )  (1 \otimes  \Delta^{b_2, b_3+\ldots+b_N}_{\frac{\pi}{2} + \epsilon} )
  \Delta^{b_1,b_2+\ldots+ b_N}_{\frac{\pi}{2} + \epsilon}(g) =\\
  = \tau^{-b_2 - \ldots - b_N} \otimes\tau^{-b_3 - \ldots -
    b_N}\otimes \cdots \otimes \tau^{- b_N} \otimes 1 (
  F^{b_1,\ldots,b_N}_{\frac{\pi}{2}} \cdot\\
  \cdot (1 \otimes \cdots \otimes 1 \otimes \Delta^{b_{N-1},b_N}_{\frac{\pi}{2} -
    \epsilon} )  (1 \otimes  \Delta^{b_2, b_3+\ldots+b_N}_{\frac{\pi}{2} - \epsilon} )
  \Delta^{b_1,b_2+\ldots+ b_N}_{\frac{\pi}{2} - \epsilon}(g)
  (F^{b_1,\ldots,b_N}_{\frac{\pi}{2}})^{-1}),
\end{multline}
and
\begin{multline}
  \label{eq:102}
  (1 \otimes \cdots \otimes 1 \otimes \Delta^{b_{N-1},b_N}_{
    -\frac{\pi}{2} + \epsilon} ) (1 \otimes \Delta^{b_2,
    b_3+\ldots+b_N}_{-\frac{\pi}{2} + \epsilon} )
  \Delta^{b_1,b_2+\ldots+ b_N}_{-\frac{\pi}{2} + \epsilon}(g) =\\
  = 1 \otimes \tau^{-b_1} \otimes \tau^{-b_1 - b_2}\otimes \cdots
  \otimes \tau^{-b_1 - \cdots - b_{N-1}} (
  F^{b_1,\ldots,b_N}_{-\frac{\pi}{2}} \cdot\\
  \cdot (1 \otimes \cdots \otimes 1 \otimes
  \Delta^{b_{N-1},b_N}_{-\frac{\pi}{2} - \epsilon} ) (1 \otimes
  \Delta^{b_2, b_3+\ldots+b_N}_{-\frac{\pi}{2} - \epsilon} )
  \Delta^{b_1,b_2+\ldots+ b_N}_{-\frac{\pi}{2} - \epsilon}(g)
  (F^{b_1,\ldots,b_N}_{-\frac{\pi}{2}})^{-1}),
\end{multline}
where
\begin{equation}
  \label{eq:98}
  F^{b_1,\ldots,b_N}_{\pm \frac{\pi}{2}} = \prod_{i<j} \left(F^{b_i,b_j}_{\pm \frac{\pi}{2}}\right)^{ij},
\end{equation}
  \end{enumerate}
  
\end{thm}
\begin{proof}
  \begin{enumerate}
  \item Acting with $\tau^{-n}$ on both sides of Eq.~\eqref{eq:20} we
    reduce the identity to the case $n=0$, where
    $\Delta_{-\epsilon}^{b_1, b_2} = \Delta_{\mathrm{DJ}}^{b_1,
      b_2}$. Using Eq.~\eqref{eq:99} we find for $b_2 \in
    \mathbb{Z}_{<0}$
    \begin{equation}
      \label{eq:101}
      (1 \otimes \Delta^{b_2,b_3}_{ - \epsilon} )
      (F^{b_1,b_2+b_3}_0) = F^{b_1,b_2}_0 \otimes 1.
    \end{equation}
    Applying identity~\eqref{eq:101} iteratively we get the
    expression~\eqref{eq:100} for the iterated Drinfeld twist.

  \item The currents $\psi^{\pm}(z)$ are group-like with respect to
    all the asymptotic coproducts $\Delta^{b_1,b_2}_{\pm \frac{\pi}{2}
      \pm \epsilon}$. This implies
    \begin{equation}
      \label{eq:103}
      (1 \otimes \Delta^{b_2,b_3}_{ \pm \frac{\pi}{2}
        \pm \epsilon} )
      (F^{b_1,b_2+b_3}_{\pm \frac{\pi}{2}}) =
      \left(F^{b_1,b_2}_{\pm \frac{\pi}{2}}\right)^{(12)}
      \left(F^{b_1,b_3}_{\pm \frac{\pi}{2}}\right)^{(13)}.      
    \end{equation}
    Using Eq.~\eqref{eq:103} iteratively, we get~\eqref{eq:98}. To
    find the action of the automorphisms $\tau$ on the multiple tensor
    factors we use the fact that asymptotic coproducts are invariant
    under $\tau$, i.e.\
    \begin{equation}
      \label{eq:104}
      \Delta^{b_2,b_3}_{ \pm \frac{\pi}{2}
        \pm \epsilon} (\tau(g)) = (\tau \otimes \tau )\Delta^{b_2,b_3}_{ \pm \frac{\pi}{2}
        \pm \epsilon} (g).
    \end{equation}
    Eq.~\eqref{eq:104} together with Eqs.~\eqref{eq:42}, \eqref{eq:43}
    gives Eqs.~\eqref{eq:97}, \eqref{eq:102}.
\end{enumerate}
\end{proof}

\begin{rmk}
  Notice that the iterated Drinfeld twist~\eqref{eq:100} for the
  antidominantly shifted algebra contains only $N-1$ terms, whereas a
  similar standard calculation in the unshifted case would have
  yielded $\frac{N(N-1)}{2}$ factors --- the number of crossings it
  takes to invert the order of $N$ strands. The hard wall twists
  behave like the unshifted ones (Eq.~\eqref{eq:98}). The ultimate
  reason for this is particularly simple structure of the shifted
  coproduct~\eqref{eq:99}.
\end{rmk}

\paragraph{Reversing the order of factorisation.}
\label{sec:revers-fact-order}
In~\cite{Terasaki,Sugawara} it was shown that the universal $R$-matrix
for Drinfeld-Jimbo coproduct on the unshifted algebra $U_{\bm{v}}(L
\mathfrak{sl}_2)$ can be factorised in \emph{two different} ways
corresponding to clockwise and anti-clockwise ordering of wall
Drinfeld twists. The twists themselves are also different
\emph{except} the first and the last factors in the product. Let us
show that this results can also be applied to the
$R$-matrix~\eqref{eq:73}.

\begin{prop}[\cite{FT1}]
  Let $b \in \mathbb{Z}_{\leq 0}$ and let $\mathcal{B}_{-\epsilon}^0$,
  $\mathcal{B}_{\pi-\epsilon}^0$ (resp.~$\mathcal{B}_{-\epsilon}$,
  $\mathcal{B}_{\pi-\epsilon}$) be Borel subalgebras in the unshifted
  algebra $U_{\bm{v}}(L \mathfrak{sl}_2)$ (resp.~shifted algebra
  $U_{\bm{v}}^b(L \mathfrak{sl}_2)$). Then $\mathcal{B}_{-\epsilon}^0
  \simeq \mathcal{B}_{-\epsilon}$ by the identification of the
  Drinfeld current generators and the homomorphism $l_b:
  \mathcal{B}_{\pi-\epsilon}^0 \to \mathcal{B}_{\pi-\epsilon}$ defined
  by
  \begin{align}
    \label{eq:88}
    l_b(e_{-n}) = e_{-n},\qquad     l_b(f_{-n}) = f_{b-n}, \qquad    l_b(\psi^{-}_{-r}) = \psi^{-}_{b-r}
  \end{align}
  is an embedding.
\end{prop}
\begin{prop}
  \label{sec:revers-order-fact}
  We have
  \begin{equation}
    \label{eq:89}
    F^{b_1, b_2}_{\left(\pi-\epsilon, \frac{\pi}{2}\right)}
    (\tau^{-b_2} \otimes 1)\left(  F^{b_1,b_2}_{\frac{\pi}{2}}  F^{b_1,
        b_2}_{\left(\frac{\pi}{2}, -\arctg (b_2)-\epsilon \right)} \right) =
    (\mathrm{id} \otimes l_{b_2})  \left(   F^{0,0}_{\left(\pi-\epsilon, \frac{\pi}{2}\right)}
      F^{0,0}_{\frac{\pi}{2}}  F^{0,0}_{\left(\frac{\pi}{2}, -\epsilon
        \right)} \right).
  \end{equation}
\end{prop}
\begin{proof}
  We have $\tau^{-b_2}(e_n) = e_{n+b_2}$. Combining with
  Eq.~\eqref{eq:88}, we get
  \begin{equation}
    \label{eq:90}
    (\tau^{-b_2}\otimes \mathrm{id})(e_n
  \otimes f_{-n}) = e_{n+b_2} \otimes f_{-n} = (\mathrm{id} \otimes
  l_{b_2}) (e_{n+b_2} \otimes f_{-n - b_2}),
  \end{equation}
  and therefore $(\tau^{-b_2}\otimes \mathrm{id})
  (F_{\arctg(n-b_2)}^{b_1, b_2}) = (\mathrm{id} \otimes l_{b_2})
  (F_{\arctg(n)}^{0,0})$. Taking the product of such factors we
  get Eq.~\eqref{eq:89}.
\end{proof}

The product in the r.h.s.\ of Eq.~\eqref{eq:89}
\begin{equation}
  \label{eq:91}
  \mathcal{R}_{-\epsilon}^{0,0} = F^{0,0}_{\left(\pi-\epsilon, \frac{\pi}{2}\right)}
  F^{0,0}_{\frac{\pi}{2}} F^{0,0}_{\left(\frac{\pi}{2}, -\epsilon
    \right)}
\end{equation}
is precisely Khoroshkin-Tolstoy expression for the universal
$R$-matrix for the Drinfeld-Jimbo coropduct on the unshifted algebra
$U_{\bm{v}}(L \mathfrak{sl}_2)$.

\begin{thm}[\cite{Terasaki,Sugawara}]
  \label{sec:revers-order-fact-1}
  There exist such factors $\widetilde{F}_{\vartheta_{*}}^{0,0} \in
  \mathcal{B}^0_{-\epsilon} \hat{\otimes}
  \mathcal{B}^0_{\pi-\epsilon}$ for $\vartheta_{*}$ corresponding to
  walls between $-\epsilon$ and $\pi-\epsilon$ that
  \begin{equation}
    \label{eq:92}
    \widetilde{F}_0^{0,0} = F_0^{0,0}, \qquad \widetilde{F}_{\frac{3\pi}{2}}^{0,0} = F_{\frac{3\pi}{2}}^{0,0},
  \end{equation}
  \begin{equation}
    \label{eq:93}
    \mathcal{R}^{0,0}_{-\epsilon} = \prod^{\to}_{-\epsilon < \vartheta_{*} <  \pi-\epsilon} \widetilde{F}_{\vartheta_{*}}^{0,0}.
  \end{equation}
\end{thm}
\begin{rmk}
  Notice the reversed ordering of the product in Eq.~\eqref{eq:93}
  compared to Eq.~\eqref{eq:74}.
\end{rmk}

Using the identification from Proposition~\ref{sec:revers-order-fact}
we can rewrite Theorem~\ref{sec:revers-order-fact-1} as a statement
for twists in the shifted algebra.

\begin{dfn}
  Let
  \begin{align}
    \label{eq:94}
    \widetilde{F}^{b_1,b_2}_{\arctg(n-b_2)} &= (\tau^{b_2} \otimes
    l_{b_2}) (\widetilde{F}^{0,0}_{\arctg(n)}) \in
    \mathcal{B}_{-\epsilon} \hat{\otimes} \mathcal{B}_{\pi-\epsilon},
    \qquad \text{for } n \in \mathbb{Z}_{\geq 0},\\
    \widetilde{F}^{b_1,b_2}_{\pi+\arctg(n)} &= (\mathrm{id} \otimes
    l_{b_2}) (\widetilde{F}^{0,0}_{\pi+\arctg(n)}) \in
    \mathcal{B}_{-\epsilon} \hat{\otimes} \mathcal{B}_{\pi-\epsilon},
    \qquad \text{for } n \in \mathbb{Z}_{\leq 1},\\
    \widetilde{F}^{b_1,b_2}_{\frac{\pi}{2}} &= (\mathrm{id} \otimes
    l_{b_2}) (\widetilde{F}^{0,0}_{\frac{\pi}{2}}) \in
    \mathcal{B}_{-\epsilon} \hat{\otimes} \mathcal{B}_{\pi-\epsilon}.
  \end{align}
  Define
  \begin{equation}
    \label{eq:96}
    \widetilde{F}^{b_1, b_2}_{(\vartheta_{+}, \vartheta_{-})} := \prod^{\to}_{\vartheta_{-}<\vartheta_{*}<\vartheta_{+}}
  \widetilde{F}^{b_1, b_2}_{\vartheta_{*}}.
  \end{equation}
\end{dfn}
  
\begin{cor}
  \label{sec:revers-order-fact-2}
  We have
  \begin{equation}
    \label{eq:95}
     F^{b_1, b_2}_{\left(\pi-\epsilon, \frac{\pi}{2}\right)}
    (\tau^{-b_2} \otimes 1)\left(  F^{b_1,b_2}_{\frac{\pi}{2}}  F^{b_1,
        b_2}_{\left(\frac{\pi}{2}, -\arctg (b_2)-\epsilon \right)}
    \right) =  
    (\tau^{-b_2} \otimes 1)\left(   \widetilde{F}^{b_1,
        b_2}_{\left(\frac{\pi}{2}, -\arctg (b_2)-\epsilon \right)}
\widetilde{F}^{b_1,b_2}_{\frac{\pi}{2}}     \right) \widetilde{F}^{b_1, b_2}_{\left(\pi-\epsilon, \frac{\pi}{2}\right)}.
  \end{equation}
\end{cor}

We will use the factorisations~\eqref{eq:95} in
sec.~\ref{sec:r-matr-repr} when we evaluate them in vector and
prefundamental representations which leads to quantum dilogarithm
identities.

\section{Drinfeld twists and $R$-matrices in representations of
  $U_{\bm{v}}^b(L\mathfrak{sl}_2)$}
\label{sec:repr-shift-quant}

In this section we define two types of representations of
$U_{\bm{v}}^b(L\mathfrak{sl}_2)$: infinite-dimensional vector
representations $\mathcal{V}$ and one-dimensional positive
prefundamental representations $L^{+}(m)$. We will need these
representations in the application of our coproduct framework to gauge
theories and integrable systems. We will evaluate wall Drinfeld twists
and $R$-matrices in tensor products of vector and prefundmental
representations.

\subsection{Two types of representations}
\label{sec:representations}

\paragraph{Vector representation}
\label{sec:vect-repr}

Vector representation can be defined as a homomorphism of the shifted
algebra into a quantum torus algebra.

\begin{dfn}
  The quantum torus algebra $\mathcal{O}_{\bm{v}^2}$ is a unital
  associative $\mathbb{C}\left(\bm{v}\right)$-algebra generated by
  $x^{\pm 1},T_{\bm{v}^2}^{\pm 1}$ satisfying the relation
  \begin{equation}
    \label{eq:2}
    T_{\bm{v}^2} x = \bm{v}^2\, x T_{\bm{v}^2}.
  \end{equation}
\end{dfn}


\begin{prop}
\label{prop:vect-rep}
  The following formulas give a homomorphism
$\rho_{-1}:U_{\bm{v}}^{(-1,-1)}(L\mathfrak{sl}_2) \to \mathcal{O}_{\bm{v}^2}$:
\begin{align}
  \label{eq:1}
  \rho_{-1}(e(z)) &= \frac{1}{\bm{v}- \bm{v}^{-1}} \delta \left( \frac{x}{z} \right) T_{\bm{v}^2}^{-1},\\
  \rho_{-1}(f(z)) &= -\frac{1}{\bm{v}- \bm{v}^{-1}} \delta \left( \bm{v}^2 \frac{x}{z} \right) T_{\bm{v}^2},\\
  \rho_{-1}(\psi^{+}(z)) &= \frac{\bm{v} \frac{x}{z}}{\left( 1 -
      \frac{x}{z} \right) \left( 1- \bm{v}^2 \frac{x}{z} \right)},  \\
    \rho_{-1}(\psi^{-}(z)) &= \frac{\bm{v}^{-1} \frac{z}{x}}{\left( 1 -
      \frac{z}{x} \right) \left( 1- \bm{v}^{-2} \frac{z}{x} \right)}. \label{eq:40}
\end{align}
\end{prop}

We also define a slightly less symmetric but more convenient homomorphism
$\rho = \rho_{-1} \circ j_{-}:U_{\bm{v}}^{(0,-2)}(L\mathfrak{sl}_2)
\to \mathcal{O}_{\bm{v}^2}$:
\begin{align}
  \label{eq:81}
  \rho(e(z)) &= \frac{1}{\bm{v}- \bm{v}^{-1}} \delta \left( \frac{x}{z} \right) T_{\bm{v}^2}^{-1},\\
  \rho(f(z)) &= -\frac{\bm{v}^2 x}{\bm{v}- \bm{v}^{-1}} \delta \left( \bm{v}^2 \frac{x}{z} \right) T_{\bm{v}^2},\\
  \rho(\psi^{+}(z)) &= \frac{\bm{v} x }{\left( 1 -
      \frac{x}{z} \right) \left( 1- \bm{v}^2 \frac{x}{z} \right)},  \\
  \rho(\psi^{-}(z)) &= \frac{\bm{v}^{-1} \frac{z^2}{x}}{\left( 1 -
      \frac{z}{x} \right) \left( 1- \bm{v}^{-2} \frac{z}{x} \right)}.\label{eq:82}
\end{align}

\begin{rmk}
  The definition~\ref{sec:repr-shift-quant} is equivalent to the
  simplest GKLO type representation~\cite{GKLO} featuring in Lemma
  11.22 in~\cite{FT1} by the $x \mapsto
  \widetilde{\mathbf{\mathsf{w}}}^2 $, $T_{\bm{v}^2} \mapsto
  \widetilde{\mathbf{\mathsf{w}}}^{-1} D$, where
  $\widetilde{\mathbf{\mathsf{w}}}$ and $D$ obey canonical
  $\bm{v}$-commutation relations $D\widetilde{\mathbf{\mathsf{w}}} =
  \bm{v} \, \widetilde{\mathbf{\mathsf{w}}} D$. The map is am
  isomorphism is we add square root of $x$ to the generators of the
  quantum torus $\mathcal{O}_{\bm{v}^2}$.
\end{rmk}
\begin{dfn}
  The formulas~\eqref{eq:1}--\eqref{eq:40} give a representation of
  $U_{\bm{v}}^{(-1,-1)}(L\mathfrak{sl}_2)$ on
  $\mathbb{C}(\bm{v})[x^{\pm 1}]$ by regarding $T_{\bm{v}^2}$ as a shift
  operator: $T_{\bm{v}^2} f(x) = f( \bm{v}^2x)$.  We call the resulting
  representation vector representation and denote it by
  $\mathcal{V}_{-1}$.  Similarly, Eqs.~\eqref{eq:81}--\eqref{eq:82}
  define representation $\mathcal{V}$ of
  $U_{\bm{v}}^{(0,-2)}(L\mathfrak{sl}_2)$.
\end{dfn}

\begin{rmk}
  $\mathcal{V}$ is infinite-dimensional and neither of highest, nor of
  lowest (loop) weight type, so it does not belong to any reasonably
  defined version of category $\mathcal{O}$ for the shifted loop
  quantum group. Nevertheless, it will turn out to be useful in our
  investigations below.
\end{rmk}

\begin{rmk}
  The image of the automorphism $\tau$ in the quantum tors
  $\mathcal{O}_{\bm{v}^2}$ is  given by conjugation with the Gaussian
  functions:
  \begin{equation}
    \label{eq:7}
    \rho(\tau(g)) =  e^{-\frac{\ln x \,(\ln x +2\ln \bm{v} )}{4 \ln \bm{v}}}
    \rho(g) e^{\frac{\ln x \,(\ln x +2\ln \bm{v} )}{4 \ln \bm{v}}}. 
  \end{equation}
  Although the Gaussian itself is not an element of the space of
  Laurent polynomials $\mathbb{C}(\bm{v})[x^{\pm 1}]$, conjugation with
  it is a well-defined automorphism of $\mathcal{O}_{\bm{v}^2}$.
  
\end{rmk}

\paragraph{Positive prefundamental representation.}
\label{sec:posit-pref-repr}
Let us introduce the prefundamental representation $L^{+}(m)$ of the
shifted quantum affine algebra.
\begin{prop}
  Let $m \in \mathbb{C}^{\times}$. The one-dimensional prefundamental
  representation $L^{+}(m)$ of $U_{\bm{v}}^{(0,1)}(L\mathfrak{sl}_2)$ is
  given by:
  \begin{align}
    \label{eq:3}
    \varphi_m(e(z)) &= 0,\\
    \varphi_m(f(z)) &= 0,\\
    \varphi_m(\psi^{+}(z)) &= 1 - \frac{m}{z},\\
    \varphi_m(\psi^{-}(z)) &= - \frac{m}{z} \left( 1 - \frac{z}{m} \right).
  \end{align}
\end{prop}

\begin{rmk}
  The automorphism $\tau$ acts trivially in $L^{+}(m)$.
\end{rmk}

\begin{rmk}
  Shift homomorphisms $i_{e,f}^{(a)}$ from
  sec.~\ref{sec:shift-homomorphisms} can be viewed as compositions of
  the action of a coproduct map $\Delta^{(b-1,1)}_{\mathrm{Dr}}$ or $\Delta^{(1,b-1)}_{\mathrm{Dr}}$ and
  evaluation of the generator in a one-dimensional prefundamental
  representation $L^{+}(a)$ with shift $1$:
  \begin{align}
    \label{eq:52}
    i_e^{(a)} &= (\varphi_a \otimes \mathrm{id} )
    \Delta^{(1,b-1)}_{\mathrm{Dr}},\\
    i_f^{(a)} &= ( \mathrm{id} \otimes \varphi_a ) \Delta^{(b-1,1)}_{\mathrm{Dr}}.\label{eq:128}
  \end{align}
\end{rmk}

\subsection{Evaluating Drinfeld twists in representations}
\label{sec:drinf-twists-repr}
\begin{prop}
  \label{sec:eval-drinf-twists}
  We have:
    \begin{align}
      \label{eq:83}
      \rho \otimes \rho (F_{\arctg(n)}^{-2,-2}) &= \left( - x_2 \left(
          \frac{x_1}{\bm{v}^2 x_2} \right)^n
        \frac{T_{\bm{v}^2,2}}{T_{\bm{v}^2,1}} ;\bm{v}^2
      \right)_{\infty}, \qquad  \text{for } n\in \mathbb{Z},\\
      \rho \otimes \rho (F_{\frac{\pi}{2}}^{-2,-2}) &=
      \frac{e^{\frac{\ln (\bm{v}x_1) \ln (\bm{v}x_2)}{2\ln \bm{v}}} }{
        \left( \frac{x_1}{x_2}; \bm{v}^2 \right)_{\infty} \left(
          \bm{v}^2\frac{x_1}{x_2}; \bm{v}^2
        \right)_{\infty}}, \label{eq:85}\\
      \rho \otimes \varphi_m (F_{\arctg(n)}^{-2,1}) &=
      1, \qquad  \text{for } n\in \mathbb{Z}, \label{eq:84}\\
      \varphi_m \otimes \rho (F_{\arctg(n)}^{1,-2}) &= 1, \qquad  \text{for } n\in \mathbb{Z},\label{eq:87}\\
      \rho \otimes \varphi_m (F_{\frac{\pi}{2}}^{-2,1}) &=
      e^{-\frac{\ln (\bm{v} x_1) \ln (-m)}{2 \ln \bm{v}}}\left(
        \bm{v}^2 \frac{x_1}{m}; \bm{v}^2
      \right)_{\infty},\label{eq:86}\\
      \varphi_m \otimes \rho  (F_{\frac{\pi}{2}}^{1,-2}) &= \left(
        \frac{m}{x_1}; \bm{v}^2
      \right)_{\infty},
    \end{align}
\end{prop}

\subsection{Evaluating $R$-matrices in representations}
\label{sec:r-matr-repr}
In this section we evaluate the shifted analogues of the $R$-matrix in
vector representations $\mathcal{V}$ and prefundamental
representations $L^{+}(m)$. For the $R$-matrix for the Drinfeld-Jimbo
coproduct we find that two reordering of factors in its factorised
expression leads to a quantum dilogarithm identities. The $R$-matrix
for the Drinfeld coproduct turns out to be diagonal when evaluated in
 vector or prefundamental representations. We will use this
 observation to prove the trace formula for Schur indices of gauge
 theories in sec.~\ref{sec:schur-index-from}.

\paragraph{Drinfeld-Jimbo $R$-matrix.}
\label{sec:drinfeld-jimbo-r}

\begin{prop}
  Let
  \begin{align}
    \label{eq:107}
    g|_{-\epsilon}^{\mathcal{V} \mathcal{V}} &:= \rho \otimes \rho
    (\Delta_{-\epsilon}^{-2,-2}(g)),\\
    g^{\mathrm{op}}|_{-\epsilon}^{\mathcal{V} \mathcal{V}} &:= \rho \otimes
    \rho
    (\Delta_{\pi-\epsilon}^{-2,-2}(g)).
  \end{align}
  We have
  \begin{equation}
  \label{eq:106}
  g^{\mathrm{op}}|_{-\epsilon}^{\mathcal{V} \mathcal{V}} =
  r_{-\epsilon}^{\mathcal{V} \mathcal{V}} g|_{-\epsilon}^{\mathcal{V} \mathcal{V}} \left(r_{-\epsilon}^{\mathcal{V} \mathcal{V}} \right)^{-1}
\end{equation}
where
\begin{equation}
  \label{eq:108}
  r_{-\epsilon}^{\mathcal{V} \mathcal{V}} = \prod_{n\geq
    1}^{\to} \left( - x_1 \left(
      \frac{x_2}{\bm{v}^2 x_1} \right)^n
    \frac{T_{\bm{v}^2,1}}{T_{\bm{v}^2,2}} ;\bm{v}^2
  \right)_{\infty}   \frac{e^{\frac{\ln (\bm{v}x_1) \ln
        (\bm{v}x_2)+\ln x_1 \,(\ln x_1 +2\ln \bm{v} )}{2\ln \bm{v}}} }{
    \left( \frac{x_1}{x_2}; \bm{v}^2 \right)_{\infty} \left(
      \bm{v}^2\frac{x_1}{x_2}; \bm{v}^2
    \right)_{\infty}}   \prod_{n\geq
    0}^{\leftarrow} \left( - x_2 \left(
      \frac{x_1}{\bm{v}^2 x_2} \right)^n
    \frac{T_{\bm{v}^2,2}}{T_{\bm{v}^2,1}} ;\bm{v}^2
  \right)_{\infty}.
\end{equation}
Eqs.~\eqref{eq:106},~\eqref{eq:108} can be understood in two
equivalent ways: either as an infinite sequence of conjugation
transformations each of which is well-defined, or one can present
$r_{-\epsilon}^{\mathcal{V} \mathcal{V}}$ as
\begin{equation}
  \label{eq:109}
  r_{-\epsilon}^{\mathcal{V} \mathcal{V}} =
  {r'}_{-\epsilon}^{\mathcal{V} \mathcal{V}} \left( -  
      \frac{x_2 x_1^2}{\bm{v}^4} 
    \frac{T_{\bm{v}^2,2}}{T_{\bm{v}^2,1}} ;\bm{v}^2
  \right)_{\infty} \left( - \frac{x_2^2x_1}{\bm{v}^2 }
    \frac{T_{\bm{v}^2,2}}{T_{\bm{v}^2,1}} ;\bm{v}^2
  \right)_{\infty} e^{\frac{\ln (\bm{v}x_1) \ln
        (\bm{v}x_2)+\ln x_1 \,(\ln x_1 +2\ln \bm{v} )}{2\ln \bm{v}}}
\end{equation}
where the last three factors act by conjugation and
${r'}_{-\epsilon}^{\mathcal{V} \mathcal{V}}$ is well-defined as a series
$\mathbb{C}[T_{\bm{v}^2,1}^{\pm 1}, T_{\bm{v}^2,2}^{\pm
  1}][[x_1/x_2]]$.
\end{prop}
\begin{proof}
  Evaluating all the terms in Eq.~\eqref{eq:73} using
  Eqs.~\eqref{eq:83},~\eqref{eq:85} we obtain Eq.~\eqref{eq:108}.
\end{proof}
\begin{prop}
  Let $m \in \mathbb{C}^{\times}$, $\vartheta \in \left(
    -\frac{\pi}{2}, \frac{\pi}{2} \right) \backslash
  \bigcup_{\vartheta_{*}}w_{\vartheta_{*}}$ and let
  \begin{align}
    \label{eq:110}
    g|_{\vartheta}^{\mathcal{V} L^{+}(m)} &:= \rho \otimes \varphi_m
    (\Delta_\vartheta^{-2,1}(g)),\\
    g^{\mathrm{op}}|_{\vartheta}^{\mathcal{V} L^{+}(m)} &:= \rho
    \otimes
    \varphi_m (\Delta_{\pi+\vartheta}^{-2,1}(g)),\\
    g|_{\vartheta}^{L^{+}(m) \mathcal{V}} &:= \varphi_m \otimes \rho 
    (\Delta_\vartheta^{1,-2}(g)),\\
    g^{\mathrm{op}}|_{\vartheta}^{L^{+}(m) \mathcal{V}} &:= \varphi_m
    \otimes \rho
     (\Delta_{\pi+\vartheta}^{1,-2}(g)).\label{eq:113}
  \end{align}

  We have
  \begin{align}
    \label{eq:111}
    g^{\mathrm{op}}|_{\vartheta}^{\mathcal{V} L^{+}(m)} &=
    r_{\vartheta}^{\mathcal{V} L^{+}(m)} g|_{\vartheta}^{\mathcal{V} L^{+}(m)} \left(r_{\vartheta}^{\mathcal{V} L^{+}(m)} \right)^{-1},\\
    g^{\mathrm{op}}|_{\vartheta}^{L^{+}(m)\mathcal{V}} &=
    r_{\vartheta}^{L^{+}(m) \mathcal{V}} g|_{\vartheta}^{L^{+}(m)
      \mathcal{V}} \left(r_{\vartheta}^{L^{+}(m) \mathcal{V}} \right)^{-1}\end{align}
where
\begin{align}
  \label{eq:112}
  r_{\vartheta}^{\mathcal{V} L^{+}(m)} &= e^{-\frac{\ln (\bm{v} x_1) \ln (-m)}{2 \ln \bm{v}}}\left(
    \bm{v}^2 \frac{x_1}{m}; \bm{v}^2
  \right)_{\infty},\\
  r_{\vartheta}^{L^{+}(m) \mathcal{V}} &= \left( \frac{m}{x_1}; \bm{v}^2
  \right)_{\infty},\label{eq:114}
\end{align}
where the factors~\eqref{eq:112}, \eqref{eq:114} are understood as
acting by conjugation on the quantum torus.
\end{prop}
\begin{rmk}
  Notice that the shifted analogues of the $R$-matrix for
  prefundamental representation~\eqref{eq:112}, \eqref{eq:114} are
  independent of $\vartheta$ as long as $\frac{\pi}{2} <\vartheta <
  \frac{\pi}{2}$. This is because all soft wall Drinfeld twists, when
  evaluated in the prefundamental representation, become trivial. The
  coproducts for different $\vartheta$ in a given half-plane are
  obtained by successively conjugating with these trivial factors.
\end{rmk}

\paragraph{Reordering and quantum dilogarithm identities.}
\label{sec:conv-orders-diff}
Let us evaluate the reordering identity from
Theorem~\ref{sec:revers-order-fact-1} in vector representations. In
fact, since vector representations are representations of the shifted
algebra, we will need the image of the identity from
Theorem~\ref{sec:revers-order-fact-1} under the embedding of the Borel
subalgebras into the shifted algebra. It is provided by
Corollary~\ref{sec:revers-order-fact-2}.

In~\cite{Terasaki, Sugawara} homomorphisms
\begin{gather}
  \label{eq:116}
  \pi^{+}:
  \mathcal{B}_{-\epsilon}^0 \to \mathcal{O}_{\bm{v}^2},\\
  \pi^{-}: \mathcal{B}_{\pi-\epsilon}^0 \to \mathcal{O}_{\bm{v}^2}
\end{gather}
from unshifted Borel subalgebras to quantum tori were introduced. They
are defined by the $\bm{v}^2$-commutation relations satisfied by
the images of the Drinfeld-Jimbo generators $E_i$, $F_i$ of
$U_{\bm{v}}(L \mathfrak{sl}_2)$:
\begin{align}
  \label{eq:117}
  \pi^{+}(E_0)\pi^{+}(E_1) &= \bm{v}^2\pi^{+}(E_1)\pi^{+}(E_0),\\
  \pi^{+}(F_0)\pi^{+}(F_1) &= \bm{v}^2\pi^{+}(F_1)\pi^{+}(F_0).
\end{align}
Here $\mathcal{B}_{-\epsilon}^0$, $\mathcal{B}_{\pi-\epsilon}^0$ are
Borel subalgebras of the unshifted algebra $U_{\bm{v}}(L
\mathfrak{sl}_2)$.

It was proven in~\cite{Terasaki, Sugawara} that the image of all the
wall Drinfeld twists $\widetilde{F}^{0,0}_{\vartheta_{*}}$ with
$\vartheta_{*} \in \left(0,\frac{3\pi}{2} \right)$ under
$\pi^{+}\otimes \pi^{-}$ become trivial and only the images of
$\widetilde{F}^{0,0}_0$ and $\widetilde{F}^{0,0}_{\frac{3\pi}{2}}$
remain the same as the wall Drinfeld twists in the standard
(counter-clockwise) ordering.

\begin{thm}[\cite{Terasaki, Sugawara}]
  \begin{align}
    \label{eq:118}
    \pi^{+}\otimes \pi^{-} (\widetilde{F}^{0,0}_{\vartheta_{*}})& =1,
    \qquad \text{for all walls } \vartheta_{*} \in
    \left(0,\frac{3\pi}{2} \right),\\
    \pi^{+}\otimes \pi^{-} (\widetilde{F}^{0,0}_0) &= \pi^{+}\otimes
    \pi^{-} (F^{0,0}_0),\\
    \pi^{+}\otimes \pi^{-} (\widetilde{F}^{0,0}_{\frac{3\pi}{2}}) &= \pi^{+}\otimes \pi^{-} (F^{0,0}_{\frac{3\pi}{2}}),
  \end{align}
  and therefore
  \begin{equation}
    \label{eq:119}
    \pi^{+}\otimes \pi^{-} (\mathcal{R}_{-\epsilon}^{0,0})
    =\pi^{+}\otimes \pi^{-} (F^{0,0}_0 F^{0,0}_{\frac{3\pi}{2}}).
  \end{equation}
  where $\mathcal{R}_{-\epsilon}^{0,0}$ is defined by
  Eq.~\eqref{eq:93}.
\end{thm}

We claim that in the setting of the shifted algebra the homomorphisms
$\pi^{\pm}$ extends from the Borels to the whole shifted algebra
$U_{\bm{v}}^{-2}(L \mathfrak{sl}_2)$ and coincides with homomorphism
$\rho$ from Eqs.~\eqref{eq:81}--\eqref{eq:82}.
\begin{prop}
  $E_i \in \mathcal{B}_{-\epsilon}^0$ (resp.~$F_i \in
  \mathcal{B}_{\pi-\epsilon}^0$) $\rho(g)$ satisfies the same
  commutation relations as $\pi^{+}(l_{-2}(E_i))$
  (resp.~$\pi^{-}(l_{-2}(F_{i}))$).
\end{prop}
\begin{proof}
  Commutation relations for the images of the generators $E_i$, $F_i$
  can be checked directly.
\end{proof}

As shown in \cite{Terasaki, Sugawara}, equality~\eqref{eq:119} between
two factorised expression for the unshifted $\mathcal{R}$-matrix leads
to an identity for quantum dilogarithms.

The same identity is natural in the vector representations of the
shifted algebra. More specifically, we find:
\begin{equation}
  \label{eq:120}
  {r'}_{-\epsilon}^{\mathcal{V} \mathcal{V}} = \left( - 
      \frac{x_1^3}{\bm{v}^6} \frac{T_{\bm{v}^2,2}}{T_{\bm{v}^2,1}} ;\bm{v}^2
  \right)_{\infty} \left( - 
    \frac{x_2}{\bm{v}^2} 
    \frac{T_{\bm{v}^2,1}}{T_{\bm{v}^2,2}} ;\bm{v}^2 
  \right)_{\infty}
\end{equation}
where ${r'}_{-\epsilon}^{\mathcal{V} \mathcal{V}}$ is defined in
Eq.~\eqref{eq:109}.

\paragraph{Drinfeld $R$-matrix.}
\label{sec:drinfeld-formal-r}
We prove that the shifted version of the $R$-matrix for asymptotic
coproducts evaluated in vector or prefundamental representations is diagonal.
\begin{prop}
  \label{sec:drinfeld-r-matrix}
  Let
  \begin{equation}
    \label{eq:121}
    r_{\frac{\pi}{2}}^{\mathcal{V}\mathcal{V}} = \rho \otimes \rho
    (F_{\left( \frac{3\pi}{2}, \frac{\pi}{2} \right)} F^{b_1, b_2}_{\frac{\pi}{2}})
  \end{equation}
  be the $R$-matrix for Drinfeld coproduct evaluated in a pair of
  vector representations. We have
  \begin{equation}
    \label{eq:122}
    r_{\frac{\pi}{2}}^{\mathcal{V}\mathcal{V}} = \rho \otimes \rho
    (F^{b_1, b_2}_{\frac{\pi}{2}}) = \frac{e^{\frac{\ln (\bm{v}x_1) \ln (\bm{v}x_2)}{2\ln \bm{v}}} }{
      \left( \frac{x_1}{x_2}; \bm{v}^2 \right)_{\infty} \left(
        \bm{v}^2\frac{x_1}{x_2}; \bm{v}^2
      \right)_{\infty}}.
  \end{equation}
\end{prop}
\begin{proof}
  One can check explicitly that that in vector representations
  conjugation with function~\eqref{eq:122} takes asymptotic coproduct
  $\Delta_{\frac{\pi}{2}-\epsilon}^{-2,-2}$ of the Drinfeld generating
  currents $e(z)$, $f(z)$, $\psi^{\pm}(z)$ to their opposite
  asymptotic coproduct.
\end{proof}

\begin{cor}
  Let $g \in U_{\bm{v}}^{(-2N,-2N)}(L \mathfrak{sl}_2)$ and let
  $g|_{\frac{\pi}{2}-\epsilon}^{\mathcal{V}^{\otimes N}}$ (resp.~$g|_{\frac{\pi}{2}+\epsilon}^{\mathcal{V}^{\otimes N}}$) denote its
  action on $\mathcal{V}^{\otimes N}$ using the coproduct
  $\Delta_{\frac{\pi}{2} - \epsilon}$ (resp.~$\Delta_{\frac{\pi}{2} +
    \epsilon}$). Then we have
  \begin{equation}
    \label{eq:123}
    g|_{\frac{\pi}{2}+\epsilon}^{\mathcal{V}^{\otimes N}} =
    r_{\frac{\pi}{2}}^{\mathcal{V}^{\otimes N}}
    g|_{\frac{\pi}{2}-\epsilon}^{\mathcal{V}^{\otimes N}} \left( r_{\frac{\pi}{2}}^{\mathcal{V}^{\otimes N}}   \right)^{-1},
  \end{equation}
  where
  \begin{equation}
    \label{eq:124}
   r_{\frac{\pi}{2}}^{\mathcal{V}^{\otimes N}} = e^{\sum_{i=1}^{N-1}
     (N-i) \frac{\ln x_i \,(\ln
        x_i +2\ln \bm{v} )}{2 \ln \bm{v}}} \prod_{i<j}^N \frac{e^{\frac{\ln (\bm{v}x_i) \ln (\bm{v}x_j)}{2\ln \bm{v}}} }{
      \left( \frac{x_i}{x_j}; \bm{v}^2 \right)_{\infty} \left(
        \bm{v}^2\frac{x_i}{x_j}; \bm{v}^2
      \right)_{\infty}}. 
  \end{equation}
\end{cor}
\begin{proof}
  One applies Proposition~\ref{sec:drinfeld-r-matrix} and
  Eq.~\eqref{eq:98} iteratively to $N$ tensor factors.
\end{proof}

\section{Wall-crossing in $\mathcal{N}=2$ $U(N_c)$ gauge theories with $N_f$
  fundamental hypermultiplets}
\label{sec:wall-cross-mathc}
In this section we use the identification between the wall Drinfeld
twists and stable BPS particles to analyze the spectrum of
four-dimensional $\mathcal{N}=2$ gauge theories with gauge group
$U(N_c)$ and $N_f$ hypermultiplets in fundamental representation of
the gauge group.

As we have explained in the Introduction the BPS spectrum of these
theories is obtained by changing the phase parameter of the coproduct
$\vartheta \to \vartheta + \pi$ and taking a product of the
encountered wall Drinfeld twists. The Drinfeld twists need to be
evaluated in the representation $\mathcal{V}^{\otimes N_c} \otimes
\bigotimes_{i=1}^{N_f} L^{+}(m_i)$.

Before analyzing the IR BPS spectrum let us notice that the shifted
algebra $U_{\bm{v}}^b(L \mathfrak{sl}_2)$ has a tentative relation to
the UV properties of the gauge theory, i.e. its non-perturbative
duality group. We expect the following:
\begin{conj}
  Automorphism group of the algebra $U_{\bm{v}}^{N_f - 2N_c}(L
  \mathfrak{sl}_2)$ coincides with UV duality group of the $4d$
  $\mathcal{N}=2$ $U(N_c)$ gauge theory with $N_f$ hypermultiplets in
  fundamental representation.
\end{conj}

For $N_f - 2N_c<0$ the nontrivial automorphisms are $\tau$ and
$\lambda$ corresponding to $2\pi$ rotation of the theta-angle and
charge conjugation respectively. For the superconformal case $N_f -
2N_c=0$ an additional nontrivial automorphism $\sigma$ appears (see
Eq.~\eqref{eq:48}) we expect an isomorphism between map between the
automorphism group $\overline{\mathrm{Br}}_{A_1^{(1)}} = \mathbb{Z} *
\mathbb{Z}_2$ and the UV electro-magnetic duality group $\Gamma_0(2)
\subset SL(2,\mathbb{Z})$.

\subsection{$U(1)$ theory with one charged hypermultiplet}
\label{sec:u1-theory-with}

As a warm-up exercise consider the case of $N_c=N_f = 1$ corresponding
to the representation $\mathcal{V} \otimes L^{+}(m)$ where $m$ is the
exponentiated mass of the hypermultiplet.

The quantized $K$-theoretic Coulomb branch algebra
$\mathcal{A}^{N_c,N_f}_{\bm{v}}$ can be written very explicitly. Let
us choose $-\frac{\pi}{2} < \vartheta \frac{\pi}{2} $. The algebra is
generated by
\begin{align}
  \label{eq:115}
  \rho \otimes \vartheta_m (\Delta_{\vartheta}^{-2,1}(e(z)))
  &= \frac{\left( 1 - \frac{m}{z} \right)}{\bm{v}- \bm{v}^{-1}} \delta \left( \frac{x}{z} \right) T_{\bm{v}^2}^{-1},\\
  \rho \otimes \vartheta_m (\Delta_{\vartheta}^{-2,1}(f(z))) &= -\frac{\bm{v}^2 x}{\bm{v}- \bm{v}^{-1}} \delta \left( \bm{v}^2 \frac{x}{z} \right) T_{\bm{v}^2},\\
  \rho \otimes \vartheta_m (\Delta_{\vartheta}^{-2,1}(\psi^{+}(z))) &=
  \frac{\bm{v} x \left( 1 - \frac{m}{z} \right) }{\left( 1 -
      \frac{x}{z} \right) \left( 1- \bm{v}^2 \frac{x}{z} \right)},  \\
  \rho \otimes \vartheta_m (\Delta_{\vartheta}^{-2,1}(\psi^{-}(z))) &= - \frac{\bm{v}^{-1} \frac{m z}{x} \left( 1 -
      \frac{z}{m} \right)}{\left( 1 - \frac{z}{x} \right) \left( 1-
      \bm{v}^{-2} \frac{z}{x} \right)}.\label{eq:125}
\end{align}

According to Proposition~\ref{sec:eval-drinf-twists} there are only
two wall Drinfeld twists corresponding to the hard walls $\vartheta =
\pm \frac{\pi}{2}$. They correspond to the elementary massive
hypermultiplet and its antiparticle. The wall-crossing is implemented
by conjugation with $\rho \otimes \vartheta_m (F_{\pm
  \frac{\pi}{2}}^{-2,1})$ \emph{and} at the $+\frac{\pi}{2}$ wall
conjugating with Gaussian $ e^{-\frac{\ln (\bm{v} x_1) \ln (-m)}{2 \ln
    \bm{v}}+\frac{\ln x \,(\ln x +2\ln \bm{v} )}{4 \ln \bm{v}}}$.

This example was considered in some detail in~\cite{GMN} where the
generators of the algebra had $2\pi$-quasi-periodic dependence on
$\vartheta$. With our Drinfeld twists the
generators~\eqref{eq:115}--\eqref{eq:125} are always $2\pi$-periodic
in $\vartheta$. The discrepancy is explained by the Gaussian factor
which is automatically included in our framework but does not appear
in~\cite{GMN}.

\subsection{Pure $U(2)$ theory}
\label{sec:u2-theory}
This is the first nontrivial example in which there are infinitely
many walls and chambers. There are also two regions in the vacuum
moduli space: the weak coupling and the strong coupling regions.  We
show that our approach indeed gives the known answers for the spectrum
in both cases.

\paragraph{Weak coupling}
\label{sec:weak-coupling}
The spectrum at weak coupling can be found by evaluating the wall
Drinfeld twists in a tensor product of two vector representations. We
have done this in Proposition~\ref{sec:eval-drinf-twists}. There is an
infinite number of soft wall Drinfeld twists at $\vartheta =
\arctg(n)$ corresponding to an infinite tower of dyonic BPS particles
and the hard wall Drinfeld twists corresponding to the massive vector
bosons. Notice that the hard wall Drinfeld twists produce a pair of
quantum dilogarithms~\eqref{eq:85} unlike the soft wall twists which
give a single dilogarithm~\eqref{eq:83}. This indicates that the
vector bosons are in spin-1 supermultiplet.

One can find the generating currents of the quantised $K$-theoretic
Coulomb branch algebra in any chamber $\mathcal{C}_{\vartheta}$ by
evaluating $\rho \otimes \rho (\Delta^{-2,-2}_{\vartheta}(g))$.  The
Gaussians arising from the hard wall Drinfeld twists at $\vartheta =
\pm \frac{\pi}{2}$ and from the action of the automorphism $\tau$
ensure that the generating currents are $2\pi$-periodic in
$\vartheta$.

\paragraph{Strong coupling}
\label{sec:strong-coupling}
In the strong coupling region the ordering of the phases of the
central charges of the BPS states changes, and one arrives at the
clockwise factorisation of the $R$-matrix which we analyzed in
sec.~\ref{sec:r-matr-repr}. Two expressions for the $R$-matrix (see
Eq.~\eqref{eq:120}) lead to the identity between an infinite product
of quantum dilogarithm and a product of two of them. The resulting
picture has four walls corresponding to two stable dyonic BPS
particles and their antiparticles.

\subsection{Pure $U(N_c)$ theory at weak coupling}
\label{sec:weak-coupling-wall}

Evaluating the wall Drinfeld twists in $\mathcal{V}^{\otimes N_c}$
using Theorem~\ref{sec:twist-iter-copr-1} we find that each soft wall
$\vartheta = \arctg (n)$ gives rise to the following product of
quantum dilogarithms:
\begin{equation}
  \label{eq:126}
  \rho \otimes \cdots \otimes \rho (F_{\arctg(n)}^{-2,\ldots,-2}) = \prod_{i=1}^{
    \begin{smallmatrix}
      \leftarrow\\
      N_c
    \end{smallmatrix}
}\left( - x_{i+1} \left(
      \frac{x_i}{\bm{v}^2 x_{i+1}} \right)^n
    \frac{T_{\bm{v}^2,i+1}}{T_{\bm{v}^2,i}} ;\bm{v}^2
  \right)_{\infty}.
\end{equation}
The spectrum of BPS particles in this case was analyzed
in~\cite{Fraser:1996pw}. The quantum dilogartihms~\eqref{eq:126}
correspond to the dyons charged under the IR gauge group $U(1)^{N_c}$
with electric and magnetic charge vectors being parallel and
proportional to the simple roots $(0,\ldots,0,1,-1,0,\ldots,0)$ of
$A_1$. This type of spectrum is valid when all the vacuum moduli $a_i$
have the same phase.

To go beyond that locus in the vacuum moduli space we need to change
the coproduct acting only on \emph{some} tensor factors in
$\mathcal{V}^{\otimes N_c}$, not all of them at once. An example of
such a combination would be $\rho \otimes \rho \otimes \rho (1 \otimes
\Delta_{\arctg(m)-\epsilon}^{-2,-2}
\Delta^{-2,-4}_{\arctg(n)-\epsilon}(g))$ with $n \neq m$, which
differs from $\rho \otimes \rho \otimes \rho (1 \otimes
\Delta_{\arctg(n)-\epsilon}^{-2,-2}
\Delta^{-2,-4}_{\arctg(n)-\epsilon}(g))$ by conjugating $(n-m)$ times
with soft wall twists. Theorem~\ref{sec:eval-drinf-twists} provides
the values of all such ``partial'' twists. One can check that the
change in the spectrum resulting from the conjugation with $\rho
\otimes \rho (F_{\arctg(n)}^{-2,-2})^{(i,i+1)}$ coincides with the
wall-crossing between weak coupling chambers found
in~\cite{Fraser:1996pw}.

The hard wall Drinfeld twist from Theorem~\ref{sec:twist-iter-copr-1}
give rise to $\frac{N(N-1)}{2}$ off-diagonal massive component of the
$U(N)$ gauge field:
\begin{equation}
  \label{eq:127}
    \rho \otimes \cdots \otimes \rho
    (F_{\frac{\pi}{2}}^{-2,\ldots,-2}) = \prod_{i<j}^{N_c} \frac{e^{\frac{\ln (\bm{v}x_i) \ln (\bm{v}x_j)}{2\ln \bm{v}}} }{
      \left( \frac{x_i}{x_j}; \bm{v}^2 \right)_{\infty} \left(
        \bm{v}^2\frac{x_i}{x_j}; \bm{v}^2
      \right)_{\infty}}.
\end{equation}

\subsection{$U(N_c)$ theory with $N_f$ fundamental hypermultiplets at
  weak coupling}
\label{sec:un-theory-with}
Adding fundamental hypermultiplets to an $U(N_c)$ gauge theory
corresponds to tensoring $\mathcal{V}^{\otimes N_c}$ with several
$L^{+}(m)$ representations. Let $-\frac{\pi}{2} < \vartheta
<\frac{\pi}{2} $. According to Eqs.~\eqref{eq:52},~\eqref{eq:128}
tensoring with an extra $L^{+}(m)$ is equivalent to taking the
homomorphisms $i_e^{(m)}$. Therefore, the Drinfeld twists resulting
from crossing the $\vartheta = \arctg(n)$ wall is given by
\begin{equation}
  \label{eq:129}
  \rho \otimes \cdots \otimes (\rho \circ i_f^{(m)}) (
  F^{-2,\ldots,-2,-1}_{\arctg(n)}) =  \rho \otimes \cdots \otimes
  \rho \left((1\otimes i_f^{(m)}(F^{b_{N-1},b_N}_{\arctg(n)}))^{(N-1,N)} \cdots (F^{b_2,b_3}_{\arctg(n)})^{(23)} 
  (F^{b_1,b_2}_{\arctg(n)})^{(12)}\right).
\end{equation}
Using the properties of quantum dilogarithm we find
\begin{equation}
  \label{eq:131}
 \rho \otimes (\rho \circ i_f^{(m)})(F^{b_{N-1},b_N}_{\arctg(n)}) = \left( - m \left(
      \frac{x_{N-1}}{\bm{v}^2 x_N} \right)^n
    \frac{T_{\bm{v}^2,N}}{T_{\bm{v}^2,N-1}} ;\bm{v}^2
  \right)_{\infty} \left( - x_N \left(
      \frac{x_{N-1}}{\bm{v}^2 x_N} \right)^n
    \frac{T_{\bm{v}^2,N}}{T_{\bm{v}^2,N-1}} ;\bm{v}^2
  \right)_{\infty}
\end{equation}
Iterating identity~\eqref{eq:131} we get the soft wall Drinfeld twist
for arbitrary number $N_f$ of fundamental hypermultiplets:
\begin{multline}
  \label{eq:132}
  \rho \otimes \cdots \otimes (\rho \circ i_f^{(m_1)} \circ\ldots
  \circ i_f^{(m_{N_f})}) (
  F^{-2,\ldots,-2,N_f-2}_{\arctg(n)}) =\\
  = \left( - \frac{(-1)^{N_f} m_1 \cdots m_{N_f}}{(\bm{v}^2 x_N)^{N-1}} \left(
      \frac{x_{N-1}}{\bm{v}^2 x_N} \right)^n
    \frac{T_{\bm{v}^2,N}}{T_{\bm{v}^2,N-1}} ;\bm{v}^2 \right)_{\infty}
  \cdots \prod_{j<k}^{N_f} \left( - \frac{m_j m_k}{\bm{v}^4 x_N} \left(
      \frac{x_{N-1}}{\bm{v}^2 x_N} \right)^n
    \frac{T_{\bm{v}^2,N}}{T_{\bm{v}^2,N-1}} ;\bm{v}^2 \right)_{\infty}
  \cdot\\
  \cdot
  \prod_{j=1}^{N_f} \left( \frac{m_j}{\bm{v}^2} \left( \frac{x_{N-1}}{\bm{v}^2 x_N}
    \right)^n \frac{T_{\bm{v}^2,N}}{T_{\bm{v}^2,N-1}} ;\bm{v}^2
  \right)_{\infty}\prod_{i=1}^{
    \begin{smallmatrix}
      \leftarrow\\
      N_c
    \end{smallmatrix}
}\left( - x_{i+1} \left(
      \frac{x_i}{\bm{v}^2 x_{i+1}} \right)^n
    \frac{T_{\bm{v}^2,i+1}}{T_{\bm{v}^2,i}} ;\bm{v}^2
  \right)_{\infty}.
\end{multline}
Eq.~\eqref{eq:132} describes a BPS dyons dressed by hypermultiplet
particles.

For the hard wall $\vartheta = \frac{\pi}{2}$ the pure gauge
answer~\eqref{eq:127} is modified as follows
\begin{multline}
  \label{eq:130}
  \rho \otimes \cdots \otimes (\rho \circ i_f^{(m_1)} \circ \ldots
  \circ i_f^{(m_{N_f})})
  (F_{\frac{\pi}{2}}^{-2,\ldots,N_f-2}) =\\
  = \prod_{i<j}^{N_c} \frac{e^{\frac{\ln (\bm{v}x_i) \ln
        (\bm{v}x_j)}{2\ln \bm{v}}} }{ \left( \frac{x_i}{x_j}; \bm{v}^2
    \right)_{\infty} \left( \bm{v}^2\frac{x_i}{x_j}; \bm{v}^2
    \right)_{\infty}} \prod_{i=1}^{N_c} \prod_{j=1}^{N_f}e^{-\frac{\ln
      (\bm{v} x_i) \ln (-m_j)}{2 \ln \bm{v}}} \left(\bm{v}^2
    \frac{x_i}{m_j} ;\bm{v}^2 \right)_{\infty}.
\end{multline}

Following the observation that Drinfeld twists acting in different
tensor factors can reproduce some weak-coupling wall-crossing
transitions, we formulate the following:

\begin{conj}
  All weak coupling wall-crossing in $\mathcal{N}=2$ theory with
  $U(N_c)$ gauge group and $N_f$ fundamental multiplets can be
  described by wall Drinfeld twists of the iterated coproduct on
  $U^{N_f - 2 N_c}_{\bm{v}}(L \mathfrak{sl}_2)$.
\end{conj}

\section{Trace formula for Schur index of $\mathcal{N}=2$ gauge
  theories}
\label{sec:schur-index-from}

Schur index counts local operators in $\mathcal{N}=2$ superconformal
gauge theories. Although the counting definition does not make sense
for asymptotically free theories, one can extend the notion of Schur
indices to these theories using the integral expression for the
index.
\begin{dfn}
  Schur index for $\mathcal{N}=2$ $U(N_c)$ gauge theory with $N_f$
  fundamental hypermultiplets is defined as
  \begin{equation}
    \label{eq:133}
    \mathcal{I}(q, \vec{m}) = (q;q)_{\infty}^{2N_c} \oint_{|x_i|=1}
    \prod_{i=1}^{N_c}\frac{dx_i}{2\pi \mathrm{i} x_i}
    \prod_{i \neq j} \left(  \frac{x_i}{x_j}; q
    \right)_{\infty} \left( q \frac{x_i}{x_j}; q  \right)_{\infty}
    \prod_{i=1}^{N_c} \prod_{j=1}^{N_f} \frac{1}{\left(
        q \frac{m_j}{x_i} ; q \right)_{\infty}\left(
        \frac{x_i}{m_j} ; q \right)_{\infty}}
  \end{equation}
\end{dfn}
In~\cite{Cordova:2015nma} a trace formula relating the Schur
index~\eqref{eq:133} and the spectrum generator of IR BPS states has
been conjectured. Let us prove it.

\begin{thm}
  Consider spectrum generator
  \begin{equation}
    \label{eq:134}
    S_{\vartheta} = \rho \otimes \cdots
  \otimes (\rho \circ i_f^{(m_1)} \circ \ldots \circ i_f^{(m_{N_f})})
  \prod^{\to}_{\vartheta < \vartheta' < \vartheta+\pi}
  (F_{\vartheta'}^{-2,\ldots, N_f-2})^{-1}.
  \end{equation}
  Let $\Tr$ be a functional on $\mathcal{O}_{\bm{v}^2}^{\otimes N_c}$
  taking the constant term of the normal-ordered expression (i.e.~all
  $T_{\bm{v}^2,i}$ are moved to the right, all $x_i$ to the left):
  \begin{equation}
    \label{eq:135}
    \Tr( x_{i_1}^{k_1} x_{i_n}^{k_n} T_{j_1}^{l_1} T_{j_m}^{l_m}) :=
    \begin{cases}
      1, &\text{if all } k_i = 0, l_j = 0,\\
      0, &\text{otherwise.}
    \end{cases}
  \end{equation}
  Then
  \begin{equation}
    \label{eq:136}
    \Tr (S_{\vartheta} S_{\vartheta + \pi}) = (q;q)_{\infty}^{-2N_c} \mathcal{I}(\bm{v}^2, \vec{m})
  \end{equation}
  where $q = \bm{v}^2$.
\end{thm}
\begin{proof}
  Let us notice that l.h.s.~of Eq.~\eqref{eq:136} does not depend on
  $\vartheta$. Indeed, when $\vartheta$ varies inside a chamber the
  spectrum generators are manifestly constant, while if $\vartheta$
  crosses a wall then $S_{\vartheta}$ is conjugated by the
  corresponding Drinfeld twists at $\vartheta$ and $\vartheta + \pi$,
  while $S_{\vartheta+\pi}$ is simultaneously conjugated by the
  inverse twists.

  Let us therefore set $\vartheta = \frac{\pi}{2}$. The spectrum
  generators $S_{\vartheta}$ is the combination of asymptotic
  $R$-matrices (in our notation, inverse thereof) inverting the order
  in the tensor product $\mathcal{V}^{\otimes N_c} \otimes
  \bigotimes_{j=1}^{N_f} L^{+}(m_j)$. We have proven in
  Proposition~\ref{sec:drinfeld-r-matrix} that this $R$matrix is
  diagonal and equal to the hard wall Drinfeld twist, which in turn is
  given by~\eqref{eq:130} (again, to get $S_{\frac{\pi}{2}}$ we need
  to take the inverse of~\eqref{eq:130}), we therefore have
  \begin{equation}
    \label{eq:137}
\Tr (S_{\vartheta} S_{\vartheta + \pi}) = \Tr \prod_{i \neq j} \left(  \frac{x_i}{x_j}; q
    \right)_{\infty} \left( q \frac{x_i}{x_j}; q  \right)_{\infty}
    \prod_{i=1}^{N_c} \prod_{j=1}^{N_f} \frac{1}{\left(
        q \frac{m_j}{x_i} ; q \right)_{\infty}\left(
        \frac{x_i}{m_j} ; q \right)_{\infty}}.
  \end{equation}
  The functional $\Tr$ acting on a function of $x_i$ reduces to taking
  its constant term, which can be rewritten as the contour integral
  reproducing Eq.~\eqref{eq:133}.
\end{proof}
\section{Conclusions}
\label{sec:conclusions}
We have described a natural family of coproducts on the shifted loop
quantum group $U_{\bm{v}}^b(L \mathfrak{sl}_2)$. The coproducts are
parametrised by the moduli space $\overline{\mathcal{M}}$ which is
partitioned into chambers by walls corresponding to the root of the
system system $A_1^{(1)}$. Each walls is associated to a Drinfeld
twist which transforms the coproducts between the neighbouring
chambers. The opposite points in the moduli space correspond to
opposite coproducts. A continuous path from the point to its opposite
passing through the walls gives rise to the factorised expression for
the shifted analogue of the universal $R$-matrix taking a coproduct to
its opposite. We evaluate the twists in vector an prefundamental
representations and find the expressions for the $R$-matrices in these
representations. We use these expressions to analyze the weak-coupling
spectrum of stable BPS states in four-dimensional $\mathcal{N}=2$
supersymmetric $U(N_c)$ gauge theories with $N_f$ fundamental
hypermultiplets, and prove the conjectured trace formula for Schur
index of these theories, first formulated in~\cite{Cordova:2015nma}.

There are several natural developments for our framework. We expect
that reordering identities like Eq.~\eqref{eq:94} can be used to
understand wall-crossing not only in the weak-coupling regime. It is
indeed so for the simplest nontrivial example of pure $U(2)$
theory. It would be interesting to find out if higher ranks and matter
can be treated as well. Generalisation to other loop quantum groups
and quantum toroidal algebras, including non-simply laced ones also
deserves further investigation. In that case the space of positive
root sets and Borel subalgebras, which can be used to define
coproducts, is much richer, and so should be the structure of the
moduli space parametrising them. Finally it would be interesting to
understand the relation of our construction to $Q$-systems and
integrable models studied in~\cite{DFK1,DFK2,DFK3}.

\section*{Acknowledgements}
\label{sec:acknowledgements}

The author would like to thank Mina Aganagic, Mikhail Bershtein,
Davide Gaiotto, Souradeep Purkayastha, Alexander Shapiro, Piotr
Su\l{}kowski, Spencer Tamagni and all the participants of the
tri-university AGQ Integrability seminar and GRIFT seminar at the
University of Edinburgh for discussions. Some of the results of this
paper have been presented at Les Diablerets workshop ``Shuffle
algebras and quantum groups'', String-Math 2026, and the University of
Aberdeen Algebra seminar.

The author has been supported by the European Research Council under
the European Union’s Horizon~2020 research and innovation programme
under grant agreement No~948885 and by the Royal Society University
Research Fellowship.

\end{document}